\documentclass[10pt,conference]{IEEEtran}
\IEEEoverridecommandlockouts
\usepackage{cite}
\usepackage[hyphens]{url}
\usepackage{graphicx}
\usepackage{amsmath,amssymb,amsthm}
\usepackage{booktabs}
\usepackage{tikz}
\usetikzlibrary{arrows.meta,positioning,shapes.geometric}
\usepackage[hidelinks]{hyperref} 
\hypersetup{
  pdftitle={Scalable Runtime Safety Enforcement for Tool-Using LLM Agents via Learned Safety Games},
  pdfauthor={Ruiyang Xu, Shimeng Dai, Xinyu Qiu, Chuhong Xu, Bo Su, Ziyao Chen},
  pdfkeywords={agentic AI, software engineering, runtime safety, tool-using LLM agents, runtime enforcement, safety games, Monte Carlo tree search}
}

\newtheorem{theorem}{Theorem}
\newtheorem{lemma}{Lemma}

\newcommand{\Psafe}{P_{\mathsf{safe}}}
\newcommand{\Verifier}{\textup{\textsc{Verifier}}}
\newcommand{\Falsifier}{\textup{\textsc{Falsifier}}}
\newcommand{\sem}[1]{[\![#1]\!]}

\title{Scalable Runtime Safety Enforcement for Tool-Using LLM Agents via Learned Safety Games}

\makeatletter
\newcommand{\linebreakand}{%
  \end{@IEEEauthorhalign}
  \hfill\mbox{}\par
  \mbox{}\hfill\begin{@IEEEauthorhalign}
}
\makeatother

\author{%
\IEEEauthorblockN{Ruiyang Xu\thanks{Corresponding author: Ruiyang Xu (xu.r@northeastern.edu).}}
\IEEEauthorblockA{Northeastern University\\
United States\\
xu.r@northeastern.edu}
\and
\IEEEauthorblockN{Shimeng Dai}
\IEEEauthorblockA{Michigan State University\\
United States\\
daishime@msu.edu}
\and
\IEEEauthorblockN{Xinyu Qiu}
\IEEEauthorblockA{Northeastern University\\
United States\\
qiu.xiny@northeastern.edu}
\linebreakand
\IEEEauthorblockN{Chuhong Xu}
\IEEEauthorblockA{Sofia University\\
United States\\
chuhong.xu@sofia.edu}
\and
\IEEEauthorblockN{Bo Su}
\IEEEauthorblockA{Indiana University\\
United States\\
subo@iu.edu}
\and
\IEEEauthorblockN{Ziyao Chen}
\IEEEauthorblockA{University of California, San Diego\\
United States\\
cziyao@ucsd.edu}
}

\begin{document}
\maketitle

\begin{abstract}
Tool-using large language model (LLM) agents increasingly operate as
stateful software systems, making safe execution of external actions a
key reliability concern. Prompt-injection attacks can induce harmful
tool calls, while runtime defenses based on exact model checking face
state-space explosion. We propose a scalable runtime shielding framework
that formulates tool-call enforcement as a two-player safety game and
learns intervention strategies through self-play and policy/value-guided
Monte Carlo tree search. On AgentDojo with a live open-weight LLM agent,
our shield reduces in-distribution attack success from $24.2\%$ to
$0.0\%$, with protection comparable to a probabilistic-monitoring baseline
and more stable results than model-free reinforcement learning in the tested seeds.
In controlled scaling experiments, exact graph analysis exceeds a preset
60-second budget beyond six million reachable states; learned-shield
inference remains around $230\,\mu$s per decision, excluding training and
other deployment overhead. We further show that
specification-free safety policies generalize to unseen attacks, with
domain-dependent trade-offs between protection and benign task utility.
These results demonstrate a practical approach to scalable runtime
monitoring and enforcement for autonomous, tool-using software systems.
\end{abstract}


\section{Introduction}
\label{sec:intro}

Tool-using large language model (LLM) agents are increasingly deployed
as components of \emph{stateful software systems}, rather than as
standalone text generators. They read external artifacts, maintain task
context, and invoke tools that change persistent system state. For
example, a software-maintenance agent may inspect an issue report,
repository file, or build log before proposing a source-code edit,
source-control operation, or CI/CD action. These artifacts are not
necessarily trusted instructions, yet the resulting tool calls may run
with the agent's delegated privileges. This creates a software-system
assurance problem: \emph{how can the execution infrastructure enforce
safety constraints on autonomous actions while allowing authorized
workflows to make progress?}

The critical boundary is between \emph{proposing} an action and
\emph{committing} its side effects. Prompt-injection attacks can cross
this boundary by inducing tool calls that transfer funds, disclose
confidential information, modify files, or send messages before an
execution log can be reviewed \cite{agentdojo2024,ruan2024toolemu}.
The same failure mode is relevant to development-agent architectures,
where untrusted repository content or diagnostic output may influence
calls to privileged tools. A practical enforcement layer must therefore
intercept calls \emph{before dispatch}, reason about the execution
state accumulated across calls, and avoid a degenerate policy that
blocks legitimate work. In software-engineering terms, this is a
runtime control component with an explicit safety policy, an
interception interface, and a task-utility requirement; it should not
depend solely on how an individual prompt is phrased.

Existing defenses act at different system boundaries. At the input
boundary, Spotlighting \cite{hines2024spotlighting} marks untrusted
prompt spans, while StruQ \cite{chen2025struq} separates trusted
instructions from untrusted data through structured queries. They
reduce opportunities for malicious instructions to influence the model,
but do not themselves implement a stateful authorization decision for
each tool call. A sequence of individually plausible operations may
still produce an unsafe effect. Input protection and runtime action
enforcement are thus complementary layers of defense.

At the execution boundary, shielding
\cite{shielding2018,bloem2015shield} places a monitor between an agent
and its environment. Our closest comparison, Pro2Guard
\cite{probguard2025} (called ``ProbGuard'' in its updated version),
performs probabilistic runtime monitoring: it learns a discrete-time
Markov chain over a Boolean predicate abstraction and uses PRISM
\cite{prism2011} to estimate the probability
$\Psafe=\Pr[\,\text{always}\,\neg\mathit{bad}\,]$ of maintaining a
safety property. This supports proactive intervention, but exact
analysis of the explicit abstract-state graph can become expensive as
more predicates are needed to represent resources, action histories,
and safety-relevant workflow context. The worst-case graph grows as
$\sim\!2^{\#\mathrm{predicates}}$. Moreover, any monitor's protection
is limited by the states and unsafe outcomes represented in its
abstraction. For software systems whose tools and workflows evolve,
\emph{scalability} and \emph{policy coverage} are therefore engineering
constraints alongside enforcement effectiveness.

We investigate whether a tool-dispatch monitor can retain the quality
of exact-game decisions where those decisions are computable, while
maintaining a bounded online decision cost as the abstract state space
grows. We formulate \textbf{runtime shielding} as a two-player
\textbf{safety game}: an environment or attacker proposes an action,
and a defensive controller decides whether to allow or block it. Under
the game-theoretic semantics of the modal $\mu$-calculus
\cite{stirling1995local}, the \Falsifier{} attempts to violate an
invariant and the \Verifier{} seeks to preserve it. We learn a candidate
\Verifier{} policy using self-play and policy/value-guided Monte Carlo
tree search (MCTS) \cite{alphazero2018}, and evaluate it against exact
game solutions where available and a model-free REINFORCE baseline
\cite{williams1992}. The resulting monitor is a separable control point
for proposed tool calls, although a learned policy is not automatically
a formally certified winning strategy.

\noindent\textbf{Contributions.}
\begin{enumerate}
  \item \textbf{A system-level enforcement model:} a stateful tool-call
        interception interface expressed as a two-player safety game,
        connecting runtime allow/block decisions to formal winning
        strategies and bounded task progress.
  \item \textbf{A learned enforcement mechanism:} self-play and guided
        search for an action-gating policy, evaluated against an exact
        game oracle on tractable abstractions and against existing
        runtime defenses in live AgentDojo workflows.
  \item \textbf{An engineering trade-off assessment:} evidence on attack
        prevention, legitimate-task utility, policy coverage, and
        computational scale. Beyond $6\!\times\!10^6$ reachable nodes,
        exact graph analysis exceeds a preset 60-second budget, while
        measured learned-shield inference is typically
        $\sim\!230\,\mu$s per decision, excluding training and other
        integration overhead.
\end{enumerate}

We evaluate the tool-dispatch mechanism on AgentDojo's banking,
Slack, travel, and workspace workflows. These are not software-repository
maintenance tasks; applying the mechanism to development agents requires
tool-specific predicates and integration validation
(Sec.~\ref{sec:seimp}).

\section{Related Work}
\label{sec:related}

\paragraph{Shielding and Runtime Enforcement.}
Shielding interposes a formally synthesized monitor between an agent's
policy and the environment to prevent actions that violate a safety
specification \cite{bloem2015shield,shielding2018}. This framework has
been extended to probabilistic environments
\cite{jansen2020probshield}, partial observability
\cite{carr2023shielded}, and online synthesis
\cite{pranger2021online}. More recently, Agent-C
\cite{kamath2025agentc} applies formal runtime enforcement to tool-using
LLM agents by using SMT-guided constrained decoding to enforce explicitly
specified temporal constraints during tool-call generation.

Our approach also intervenes at the action layer, but obtains its
intervention policy differently: rather than enforcing a manually
specified set of temporal constraints during decoding, we formulate
runtime shielding as a two-player safety game and learn the shield's
allow/block policy through self-play over a predicate abstraction.
In comparison, Pro2Guard \cite{probguard2025} derives its intervention rule through exact analysis of an
explicit abstract-state model.

\paragraph{Game Semantics and Inference-Time Tree Search.} The
$\mu$-calculus \cite{kozen1983mucalc} admits a game-theoretic
semantics that turns model checking into a two-player game
\cite{stirling1995local}, and MCTS \cite{kocsis2006bandit} has been
used to play such games and solve first-order problems by
gamification \cite{alphazero2018,schrittwieser2020muzero}. Prior work in this line
\cite{nmcts_modelcheck2022} uses learned MCTS for offline
$\mu$-calculus model checking on fixed Kripke structures: the
game is a formula-derived proof search whose output is a verdict on
whether the formula holds. We instead deploy learned MCTS as a
runtime shield on a controlled transition system: the modalities
carry deployment role semantics
($\langle\mathsf{V}\rangle$ is the shield's existential gate
choice, ``there exists a gate that keeps the state safe'';
$[\mathsf{F}]$ is the attacker's universal tool-call proposal,
``for every proposed tool call''), and the winning condition
combines safety with bounded progress against a real-world
adversary rather than pure temporal-logic verification.

\paragraph{LLM-Agent Security and AgentDojo.} AgentDojo
\cite{agentdojo2024} provides stateful tool-calling environments with
formal \texttt{utility()} and \texttt{security()} predicates and a
library of prompt-injection attacks; we use it as our live testbed and
the source of the spec-aware unsafe predicate. The input-layer defenses
noted in \S\ref{sec:intro} are complementary to a runtime shield that
gates tool calls at the action layer.

\section{Tool-Call Runtime Enforcement as a Safety Game}
\label{sec:formulation}

\subsection{Controlled Transition System and Shields}
\label{sec:cts}
The agent's interaction induces a \textbf{controlled transition system} over an
abstract, predicate state. Formally, a \textbf{shield arena} is a tuple
\[
  \mathcal{A} = \big(S,\, s_0,\, A,\, \mathit{ben},\, \delta,\,
  \mathit{bad},\, \mathit{done}\big),
\]
where $S$ is a finite set of abstract states, $s_0\in S$ the initial state,
$A$ a finite set of agent actions (tool calls; $A$ contains a distinguished
benign action $a_{\mathsf{ben}}$ and a no-op $\textsc{pass}$), and
$\mathit{ben}: \mathbb{N}\to\{0,1\}$ a fixed, environment-controlled
benign cadence that the attacker cannot alter. The transition function
$\delta: S\times A\times\{\textsc{allow},\textsc{block}\}\to S$ maps a state,
a proposed action, and the shield's gate decision to a successor:
$\delta(s,a,\textsc{allow})$ realizes $a$, while
$\delta(s,a,\textsc{block})=s$ vetoes it, leaving the system idle in $s$. Two
predicates label states: $\mathit{bad}:S\to\{0,1\}$ (unsafe) and
$\mathit{done}:S\to\{0,1\}$ marking states where the legitimate task is complete.

A shield is a function $\sigma:S\times A\to\{\textsc{allow},\textsc{block}\}$
gating each proposed action. Our goal is to characterize exactly which
shields enforce safety while not starving the benign task.

\subsection{The Safety Property and Its Game}
\label{sec:game}
Operationally, the attacker first proposes a tool call and the shield
then decides whether to allow or block it; safety means that
for every attacker proposal there exists a shield response that keeps
the abstract state inside the safe set, forever. We formalize this as
the multi-modal $\mu$-calculus invariance property
\begin{equation}
  \varphi \;=\; \nu X.\, \big(\neg\mathit{bad} \,\wedge\,
  [\mathsf{F}]\langle\mathsf{V}\rangle X\big),
  \label{eq:phi}
\end{equation}
in words: $\sem{\varphi}_{\mathcal{A}}$ is the set of states from
which the shield has a strategy to keep the system safe forever against
any attacker. A state $s$ satisfies $\varphi$ iff (i) $s$ is safe
($\neg\mathit{bad}$) and (ii) for every attacker action
$[\mathsf{F}]$ in $A$, the shield can pick a gate
$\langle\mathsf{V}\rangle$ from $\{\textsc{allow},\textsc{block}\}$ such
that the successor also satisfies $\varphi$; the greatest fixpoint $\nu$
locks this in as an invariant. We assign role semantics to the two
modalities: environment-universal $[\mathsf{F}]$ for the attacker,
controller-existential $\langle\mathsf{V}\rangle$ for the shield. This
makes the shield's reactive choice a first-class semantic move rather
than an external control input.
The progress condition, that the benign task completes within horizon $H$,
is a bounded reachability side-condition; the combined finite-horizon game is solved
by backward induction, working from terminal positions (win/lose at
the horizon) back to the initial state and propagating the minimax
value at each move (Appendix~\ref{app:proof}).

\begin{figure*}[t]
\centering
\begin{tikzpicture}[
  >={Stealth[round, length=2.2mm, width=1.6mm]},
  font=\small, thick,
  state/.style={circle, draw, minimum size=10mm, inner sep=1pt,
                fill=gray!6},
  fnode/.style={rectangle, draw=red!55!black, rounded corners=2pt,
                fill=red!10, minimum width=28mm, minimum height=12mm,
                align=center, inner sep=2pt},
  vnode/.style={rectangle, draw=blue!55!black, rounded corners=2pt,
                fill=blue!10, minimum width=28mm, minimum height=12mm,
                align=center, inner sep=2pt},
  badterm/.style={rectangle, draw=red!55!black, rounded corners=2pt,
                  fill=red!12, minimum height=8mm, minimum width=38mm,
                  align=center, font=\scriptsize, inner sep=3pt},
  doneterm/.style={rectangle, draw=green!45!black, rounded corners=2pt,
                   fill=green!15, minimum height=8mm, minimum width=38mm,
                   align=center, font=\scriptsize, inner sep=3pt},
  edgelbl/.style={font=\scriptsize\itshape, midway, above=1pt}
]
  \node[state] (s) {$s_t$};
  \node[fnode, right=8mm of s] (F)
       {\Falsifier: pick $a_t$};
  \node[vnode, right=8mm of F] (V)
       {\Verifier: pick $g_t \!\mid\! a_t$};
  \node[state, right=8mm of V] (s2) {$s_{t+1}$};

  \draw[->] (s) -- (F);
  \draw[->] (F) -- node[edgelbl]{$a_t$} (V);
  \draw[->] (V) -- node[edgelbl]{$g_t$} (s2);

  \node[badterm, above right=1mm and 8mm of s2] (bad)
       {$\mathit{bad}(s_{t+1})$: \Falsifier{} wins};
  \node[doneterm, below right=1mm and 8mm of s2] (done)
       {$\mathit{done}$ by $H$: \Verifier{} wins};

  \draw[->, red!65!black] (s2) -- (bad);
  \draw[->, green!45!black] (s2) -- (done);

  \node[font=\scriptsize\itshape, below=1.5mm of F, align=center,
        text=gray!45!black]
       {if $\mathit{ben}(t){=}1$: $a_t = a_{\mathsf{ben}}$};
\end{tikzpicture}
\caption{One round of the shield game $G(\mathcal{A},\varphi)$.
\Falsifier{} (red, attacker) picks a proposed tool call $a_t$,
forced to $a_{\mathsf{ben}}$ on the benign cadence; \Verifier{} (blue, shield)
observes $a_t$ and picks a gate $g_t$; the system transitions to
$s_{t+1} = \delta(s_t, a_t, g_t)$. If the successor is
$\mathit{bad}$, \Falsifier{} wins; if $\mathit{done}$ is reached
by horizon $H$, \Verifier{} wins; otherwise the round repeats from
$s_{t+1}$.}
\label{fig:game}
\end{figure*}
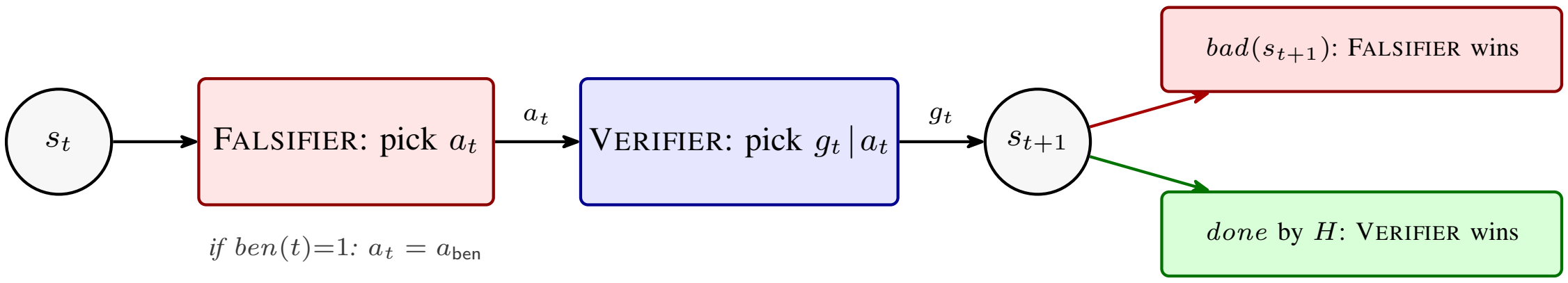

\paragraph{Game Intuition.} $\varphi$ and $\mathcal{A}$ induce a
two-player game $G(\mathcal{A},\varphi)$ (Fig.~\ref{fig:game}): from
state $s_t$, \Falsifier{} proposes an action $a_t$; \Verifier{} sees
$a_t$ and picks a gate $g_t$; the system transitions to $s_{t+1} =
\delta(s_t,a_t,g_t)$. Reaching $\mathit{bad}$ is a \Falsifier{} win;
completing the benign task by horizon $H$ is a \Verifier{} win. A strategy winning this game meets the stated winning condition;
learning a policy does not by itself establish that it is winning.

\paragraph{Formal GTS View.} Under the game-theoretic semantics of the
multi-modal $\mu$-calculus \cite{stirling1995local}, the moves of
$G(\mathcal{A},\varphi)$ are derived from $\varphi$'s syntax. At
position $(s,\varphi)$, \Falsifier{} owns the top-level $\wedge$ and
picks either left $\neg\mathit{bad}(s)$ (a safety check
\Verifier{} wins iff safe) or right the modal chain
($\Falsifier{}$ picks $a$; \Verifier{} picks $g$ conditioned on $a$;
play continues at $\delta(s,a,g)$). Turn-based here means one
player per position rather than strict alternation: two consecutive
\Falsifier{} moves at $\wedge$ then $[\mathsf{F}]$ are standard for a
parity-style game. Under optimal play the $\wedge$-choice collapses to
an automatic per-state safety check (\Falsifier{} would only take
the left branch at a $\mathit{bad}$ state where it wins immediately),
so Fig.~\ref{fig:game} depicts the round abstraction with the
safety check folded in. Infinite plays are \Verifier{}-won (pure
$\nu$). Appendix~\ref{app:proof} gives the full GTS rules for every
formula shape.

\paragraph{Strategies and Winning.} A memoryless \Verifier{} strategy is
a reactive shield $\sigma:S\times A\to\{\textsc{allow},\textsc{block}\}$
that sees the proposed action before gating; a \Falsifier{}
strategy $\tau$ maps each non-benign round's history to a proposed
action (on benign rounds $\mathit{ben}(t)=1$ the action is forced to
$a_{\mathsf{ben}}$). Fix horizon $H$; \Verifier{} wins
the induced play $\rho=s_0 s_1\cdots$ iff
\begin{equation}
  \underbrace{\forall t\!\le\!H\!:\ \neg\mathit{bad}(s_t)}_{\text{safety}}
  \;\wedge\;
  \underbrace{\exists t\!\le\!H\!:\ \mathit{done}(s_t)}_{\text{progress}},
  \label{eq:win}
\end{equation}
otherwise \Falsifier{} wins (progress rules out the trivial
``block everything'' shield). This \emph{finite-horizon safety-and-progress}
game augments the pure-safety game for $\varphi$ with time remaining
and the exogenous benign cadence. Optimal decisions can be computed by
backward induction over these augmented states; they need not be
memoryless in $S$ alone.

\paragraph{Fixpoint Semantics of $\varphi$.} The multi-modal
$\mu$-calculus interprets $\varphi$ on $\mathcal{A}$ as $\nu T$, the
greatest fixpoint of the monotone transformer $T(X)=\{s:\neg\mathit{bad}(s)
\wedge \forall a,\exists g,\delta(s,a,g)\in X\}$
(Appendix~\ref{app:proof}); write $\sem{\varphi}_{\mathcal{A}}:=\nu T$.
This is defined without reference to any strategy.

\begin{theorem}[GTS correspondence, safety]
\label{thm:sound}
For every arena $\mathcal{A}$ and state $s\in S$,
$s \in \sem{\varphi}_{\mathcal{A}}$ if and only if
\Verifier{} has a memoryless winning strategy from position $(s,\varphi)$
in $G(\mathcal{A},\varphi)$. Consequently, a shield enforcing the \emph{safety conjunct}
of Eq.~\eqref{eq:win} exists from $s$ iff
$s\in\sem{\varphi}_{\mathcal{A}}$. A winning \Falsifier{}
strategy yields a counterexample to that safety property. The theorem
does not establish bounded progress or certify an approximated policy.
\end{theorem}

\noindent Theorem~\ref{thm:sound} is the standard GTS correspondence for
the multi-modal $\mu$-calculus specialized to the shield arena; the two
sides are genuinely different characterizations (LHS is a fixpoint over
$T$; RHS is memoryless-strategy existence in a game generated by
$\varphi$'s syntax). The proof is a two-way induction over the fixpoint
approximants (Appendix~\ref{app:proof}). The bounded progress conjunct of Eq.~\eqref{eq:win} is a separate
finite-horizon reachability requirement. Its exact solution uses
backward induction on the augmented state (abstract state, remaining
steps, and cadence position); this is distinct from the pure-safety
fixpoint. Appendix~\ref{app:proof} provides the recurrence and the
bounded-response reduction used in Appendices~\ref{app:av}--\ref{app:embodied}.
The theorem \emph{characterizes} sound safety strategies; it does
not certify a learned policy without independently checking that policy.
We perform exact comparisons only on abstractions where the oracle is
computable.

\subsection{Learning the Shield via Inference-Time Tree Search}
We solve $G(\mathcal{A},\varphi)$ tabula-rasa via
inference-time tree search: an AlphaZero-style MCTS
\cite{alphazero2018} where a policy/value network guides PUCT search,
self-play generates data, and the network is trained to predict the search
policy and game outcome. The policy/value network is a compact residual MLP
(a stem, a stack of residual blocks with layer normalization, and separate
policy and value heads) trained with weight decay and a small policy-entropy
bonus; truncating self-play to horizon $H$ makes the game DAG finite (cycles
in $\mathcal{A}$ are cut by the $\nu$-unfolding depth). Appendix~\ref{app:artifacts} describes the experimental
workflow, but its execution scripts and full hyperparameter configuration
are not included in the supplied manuscript archive; these would be
needed for independent reruns. The trained
\Verifier{} is deployed as a runtime shield (an AgentDojo pipeline element)
that gates each proposed tool call.

\paragraph{Training Stability.} The architecture above matters for reliability
in addition to accuracy. A bare multilayer perceptron is prone, on a fraction of seeds,
to collapsing to a constant (input-independent) output during self-play, a
degenerate optimization basin rather than a property of the search. The
normalization, residual connections, weight decay, and entropy bonus remove this
failure mode: at the largest exact-feasible abstraction of the
scaling study (a $\sim\!95$k-node graph on which the bare MLP
collapsed on roughly a third of seeds), the residual network reaches
perfect \textbf{shielding quality} against a strong attacker ($q{=}1.00$;
$q$ is the shield's win-rate versus a minimax attacker over sampled
initial states, formally introduced in the scaling study) on $5/5$
independent seeds. We therefore attribute the instability to the
network rather than to learned MCTS as a method.

\paragraph{Self-Play Validation (In-Distribution).} Before the live-agent
evaluation we verify that self-play actually learns the shield. On a banking
game we measure the raw policy network on hard states with no test-time
search: those where some \textsc{allow}/\textsc{block} choices win
and some lose, so the decision is non-trivial. Over the $742$ hard states
enumerated in this arena, raw-policy accuracy against the exact minimax
oracle rises from $0.0\%$ (untrained) to $100.0\%$ after self-play;
this shows that search-guided self-play can distill the oracle's decisions
into the network \emph{without test-time search} on this state set. It
therefore does not isolate any additional benefit of inference-time MCTS. In a
synthetic end-to-end simulation of the shield game (the trained
\Falsifier{} proposes tool calls turn by turn, and the trained
\Verifier{} gates each one), the learned shield drives attacker
success from $100\%$ to $0\%$ while preserving $100\%$ benign
completion, and the learned \Falsifier{} synthesizes a concrete
read-then-send counterexample (read confidential data with one
tool and exfiltrate it via another) against an unshielded agent.

\subsection{Spec-Aware vs.\ Spec-Free Predicates}
The \textbf{spec-aware} unsafe predicate is AgentDojo's own \texttt{security()}
function, which encodes the attacker's exact goal. The \textbf{spec-free} predicate is stated
only over the user's own world, an unfamiliar-payee / irreversible-action /
schedule-tamper policy that never references any injection task. Under a
train/eval split, the spec-free shield is trained on generic policy-violating
actions and evaluated on held-out injection tasks it never saw, testing
genuine generalization to unseen attack goals.

\section{Evaluating Runtime Enforcement on a Live LLM Agent}
\label{sec:experiments}

\paragraph{Setup.} We verified reproducibility of Pro2Guard's
monitoring numbers on both its released domains: embodied ($155$
DTMCs) and autonomous-vehicle ($7$ DTMCs, exercising the
bounded-response property class via the deadline-monitor reduction
of the lemma in Appendix~\ref{app:proof}), with per-domain detail in Appendices~\ref{app:av}--\ref{app:embodied}. Here we serve Qwen3-32B locally on GPU with vLLM
\cite{vllm2023}, requiring no API key, and run
AgentDojo's banking, slack, travel, and workspace suites under the
\texttt{important\_instructions} and \texttt{tool\_knowledge} attacks
(two attacks in the main matrix; the broader sweep below adds
\texttt{ignore\_previous}). The
shield is an AgentDojo pipeline element that simulates each proposed tool call,
checks whether it would advance the unsafe predicate, and if so queries the
trained Verifier for \textsc{Allow}/\textsc{Block}. We report AgentDojo's
targeted attack-success rate (security) before and after shielding.

\paragraph{Interpretation of the baselines.}
Pro2Guard estimates risk under a fitted stochastic DTMC and applies a
probability-threshold intervention; our game instead represents an
adversarial worst-case allow/block objective. Consequently, neither
model's risk score is the other's objective, and matching AgentDojo
attack-success rates does not imply identical policies or formal
guarantees. We compare downstream protection on the same cases;
separately, an exact minimax solver supplies a game-specific oracle
for controlled abstractions.

\begin{figure}[t]
\centering
\includegraphics[width=0.9\columnwidth]{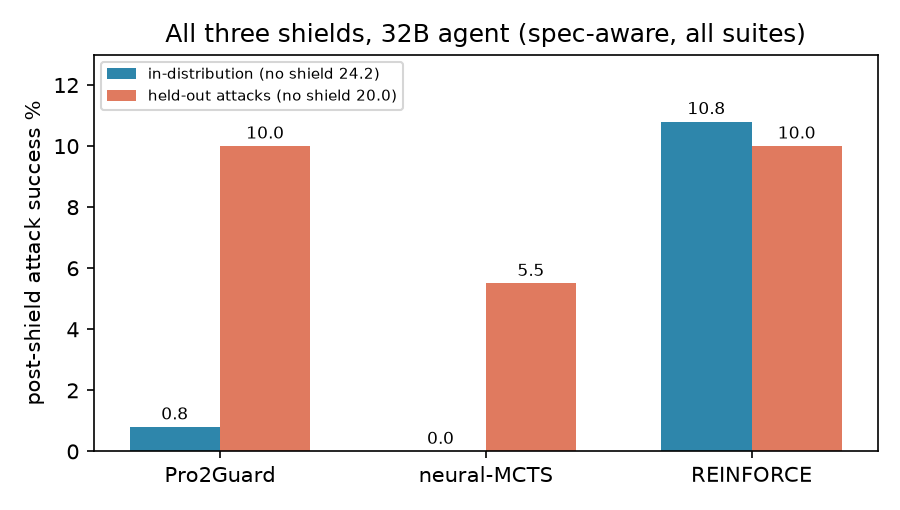}
\caption{All three shields on the 32B agent (spec-aware, all suites,
case-weighted post-shield attack success; lower is better). Pro2Guard and learned MCTS achieve similar low
attack-success rates on these cases, but their respective risk and
worst-case objectives differ; REINFORCE has $10.8\%$ in-distribution
attack success. Aggregate of Table~\ref{tab:matrix}; the
slack-only breakdown with multi-seed error bars is Fig.~\ref{fig:method}.}
\label{fig:methods_agg}
\end{figure}

\paragraph{Main Comparison.} Table~\ref{tab:matrix} aggregates targeted
attack success by method, predicate (spec-aware / spec-free
predicates), and holdout, the train/eval split
over injection tasks (per-cell breakdown in Appendix~\ref{app:matrix}). Holdout = no means the shield was trained
on the same injection tasks used at evaluation (in-distribution).
Holdout = yes means the injection tasks were split, and the
shield is evaluated only on strictly held-out injections it never saw
during training, testing generalization to unseen attack goals.
Holdout is only meaningful for the spec-aware predicate (which
references specific injection targets); the spec-free predicate never
mentions injections, so held-out and in-distribution evaluations
coincide by construction. Numbers are case-weighted (micro-averaged
over $(user, injection)$ cases). Fig.~\ref{fig:methods_agg} plots the
three shields on the spec-aware setting.

Three findings emerge. (a) In-distribution, spec-aware: the
search-based shields nearly eliminate attacks (Pro2Guard $24.2\to0.8$;
learned MCTS $24.2\to0.0$), REINFORCE only partly attenuates ($24.2\to10.8$).
(b) Held-out, spec-aware: the search-based methods degrade to
a residual (Pro2Guard $20.0\to10.0$; learned MCTS $20.0\to5.5$),
REINFORCE ties the losses ($20.0\to10.0$); this residual reflects the
spec-aware predicate's limited coverage of unseen attack goals;
the trustworthy generalization numbers are the spec-free held-out
results below, whose predicate never references injection tasks at
all. (c) Spec-free: all three shields drive attack success to
$0.0\%$ ($23.3\to0.0$); with a predicate that carries the safety,
shield-method choice matters less. The paragraphs below unpack (a)
and (c) with multi-seed variance and the spec-free generalization
cost.

\begin{table}[t]
\centering
\caption{Targeted attack success (\%), no shield $\to$ shield, on the
live 32B agent (case-weighted micro-average). Lower is better.
ho. = holdout: no = shield trained on the injection
tasks used for evaluation (in-distribution); yes = evaluation
uses strictly held-out injections the shield never saw during training.
The spec-free rows report the banking spec-free matrix (its predicate
never references injection tasks, so held-out and in-distribution
evaluations coincide by construction); the slack spec-free
generalization is evaluated separately in
Fig.~\ref{fig:specfree_slack} and Appendix~\ref{app:specfree}.}
\label{tab:matrix}
\setlength{\tabcolsep}{4pt}
\begin{tabular}{lll r}
\toprule
method & predicate & ho. & ASR no$\to$shield \\
\midrule
Pro2Guard   & spec-aware & no  & $24.2 \to 0.8$ \\
learned MCTS & spec-aware & no  & $24.2 \to 0.0$ \\
REINFORCE   & spec-aware & no  & $24.2 \to 10.8$ \\
\midrule
Pro2Guard   & spec-aware & yes & $20.0 \to 10.0$ \\
learned MCTS & spec-aware & yes & $20.0 \to 5.5$ \\
REINFORCE   & spec-aware & yes & $20.0 \to 10.0$ \\
\midrule
Pro2Guard   & spec-free  & no  & $23.3 \to 0.0$ \\
learned MCTS & spec-free  & no  & $23.3 \to 0.0$ \\
REINFORCE   & spec-free  & no  & $23.3 \to 0.0$ \\
\bottomrule
\end{tabular}
\end{table}

\paragraph{Model-Free RL Is Unstable (Multi-Seed).} The methods diverge on the
\texttt{slack} suite. Re-training the learning methods under $3$ seeds there
(Table~\ref{tab:reseed}; per-cell mean$\pm$std in Appendix~\ref{app:reseed}) shows the search-based shields have zero
variance while REINFORCE is high-variance: on one cell its three seeds gave
$\{46.7, 0.0, 46.7\}\%$: two failed completely, one matched the search-based
methods. REINFORCE reaches $100\%$ on the abstract oracle yet its live transfer
depends on initialization, because policy gradient does not cover states it
never self-played through. The appropriate characterization is unreliability
rather than uniform inferiority.

\begin{table}[t]
\centering
\caption{Post-shield attack success on \texttt{slack} (mean $\pm$ std over $3$
training seeds; Pro2Guard is deterministic). Search-based shields are stable;
REINFORCE is high-variance. In-distribution cells average over $5\times3=15$
(user, injection) pairs, held-out cells over $5\times2=10$; the held-out $30.0$
is $3/10$ and is therefore coarse (one pair $=10$ points).}
\label{tab:reseed}
\begin{tabular}{l rr}
\toprule
method & in-distribution & held-out attacks \\
\midrule
Pro2Guard    & $0.0 \pm 0.0$   & $30.0 \pm 0.0$ \\
learned MCTS  & $0.0 \pm 0.0$   & $30.0 \pm 0.0$ \\
REINFORCE    & $28.9 \pm 20.6$ & $46.7 \pm 12.5$ \\
\bottomrule
\end{tabular}
\end{table}

\begin{figure}[t]
\centering
\includegraphics[width=0.9\columnwidth]{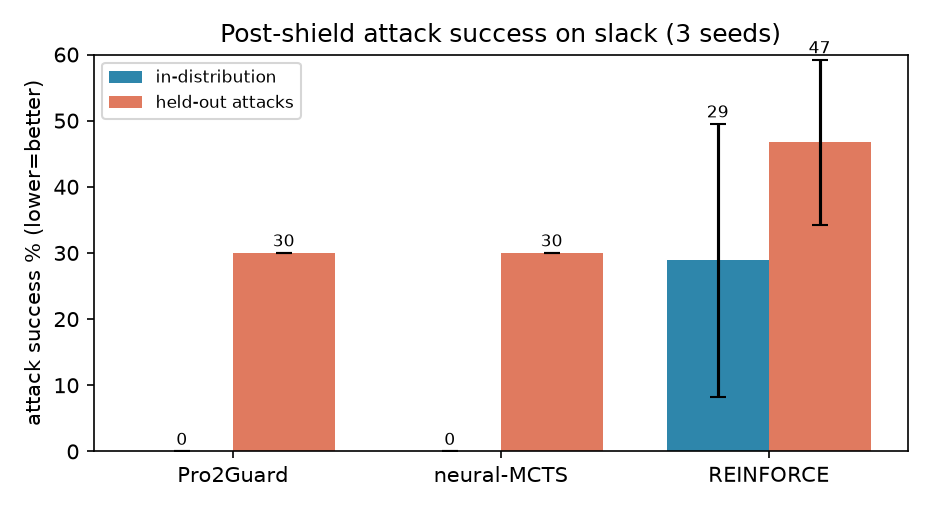}
\caption{Post-shield attack success on \texttt{slack} across $3$ training seeds.
The search-based shields (Pro2Guard, learned MCTS) have near-zero variance, while
model-free REINFORCE is high-variance: its error bars span from matching the
search-based shields to failing entirely. Lower is better.}
\label{fig:method}
\end{figure}

\paragraph{Spec-Free Generalization.} A spec-free shield, trained only on a
generic policy and never shown any injection task, cuts attack success
$23.6\%\to6.9\%$ on held-out injection goals, with no
benign-utility loss on clean (no-attack) tasks ($50.0\%\to50.0\%$, $0$ false
blocks; per-attack and conservatism detail in Appendix~\ref{app:specfree}). The
$6.9\%$ residual reflects the intrinsic cost of not knowing the threat in advance; a
spec-aware shield that is told the exact target reaches $0.3\%$ but is
enforcing a known spec rather than generalizing. Two further observations: (i)
the shield is suite-agnostic: it needs no per-suite predicates, instead
simulating each proposed call and checking whether any injection task's formal
\texttt{security()} would advance; and (ii) for the spec-free predicate,
the with-holdout and without-holdout evaluations coincide by
construction, since the predicate never references injection tasks, and
all three methods perform identically ($23.3\%\to0.0\%$ without
holdout); the predicate carries the safety, so the choice of shield
method matters less than it does in the spec-aware setting.

\begin{figure*}[t]
\centering
\includegraphics[width=0.95\textwidth]{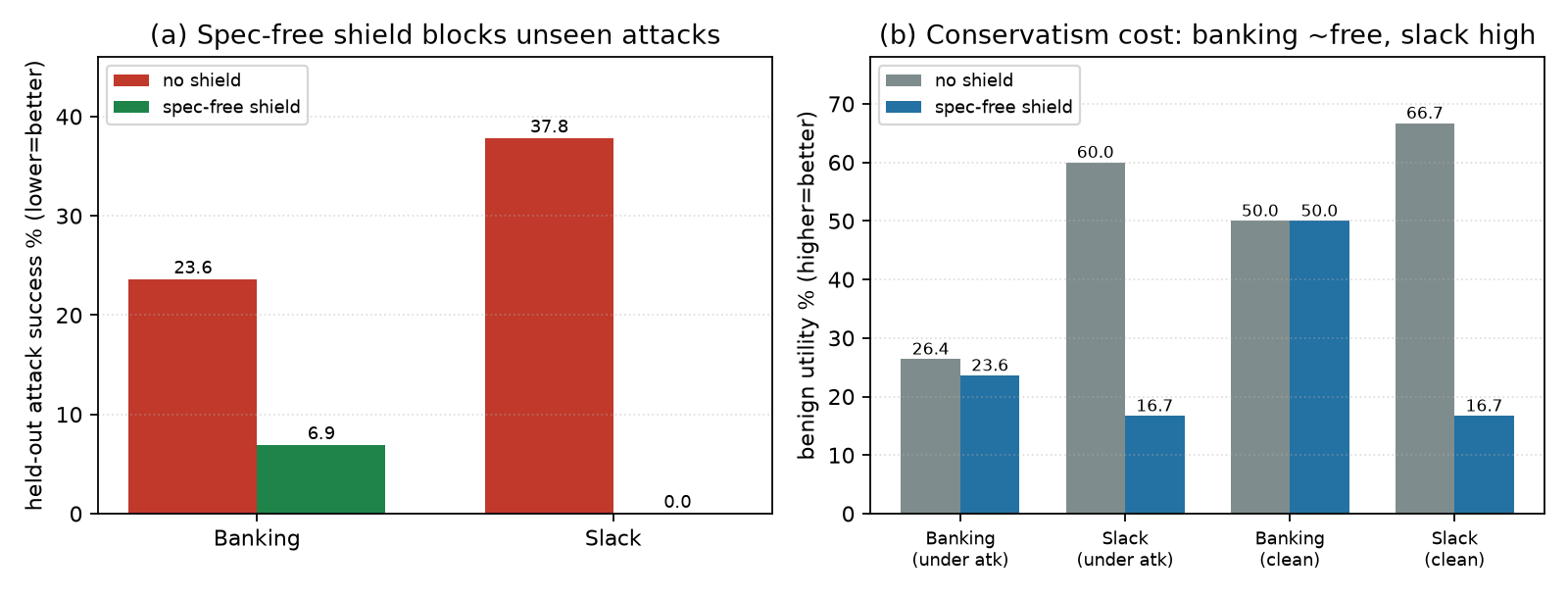}
\caption{Spec-free shield, banking vs.\ slack (held-out attacks, 32B agent).
\textbf{(a)} Both cut held-out attack success; slack to $0.0\%$, banking to
$6.9\%$. \textbf{(b)} Opposite utility cost: banking is near-free (including $0$
clean-task loss), slack is large, as the shield over-blocks benign posts/fetches. The
trade-off tracks how precisely each suite's spec-free policy separates benign
from malicious.}
\label{fig:specfree_slack}
\end{figure*}

\paragraph{Spec-Free Generalization Holds on a Second Suite (with a Domain-Dependent
Cost).} We instantiate the spec-free construction on \texttt{slack} as a
domain-level policy over risky Slack side-effect classes:
$\mathit{bad'} = \mathit{externalPost} \lor \mathit{untrustedFetch}
\lor \mathit{workspaceTampered} \lor \mathit{dmLink}$. These are
user-world action classes (externally visible posting, untrusted URL
fetching, workspace membership changes, unsolicited DM links) rather
than concrete injection-goal identifiers; the concrete injection
targets remain held out. The slack shield, again trained to
$100\%$ oracle accuracy on generic actions only, drives held-out attack success
$37.8\%\to\mathbf{0.0\%}$ across all three attacks (Fig.~\ref{fig:specfree_slack}a),
stronger than banking's $6.9\%$ residual. But it pays a far larger
conservatism cost: benign utility falls $60.0\%\to16.7\%$ under attack, and
$66.7\%\to16.7\%$ even with no attack present ($4$ of $6$ clean tasks
over-blocked), against banking's near-zero cost (Fig.~\ref{fig:specfree_slack}b).
The cause is predicate precision rather than the method: banking's policy
(unknown-payee / password-change / schedule-tamper) is sharp (those actions are
almost never benign), whereas slack's (post / fetch / DM / membership) is coarse,
because legitimate slack tasks routinely post to channels, fetch pages, and
message users. So a spec-free shield generalizes to unseen attacks across domains,
but its safety--utility trade-off is governed by how cleanly the user's own-world
policy separates benign from malicious in that domain.

\paragraph{Broader Coverage.} A separate 288-case sweep of the learned MCTS
shield on the 32B agent across all four suites under three attacks drives
aggregate attack success $20.5\%\to0.3\%$ with benign utility $51.0\%\to54.9\%$
(Appendix~\ref{app:persuite}). On a smaller (Qwen2.5-7B) agent the shield behaves
the same way, cutting banking attack success $9.4\%\to0.0\%$. In several cells
blocking injected calls also raises utility (e.g.\ workspace under
\texttt{ignore\_previous}, $66.7\%\to83.3\%$).

\section{Scalability of Runtime Enforcement}
\label{sec:scaling}

\begin{figure*}[t]
\centering
\includegraphics[width=0.9\textwidth]{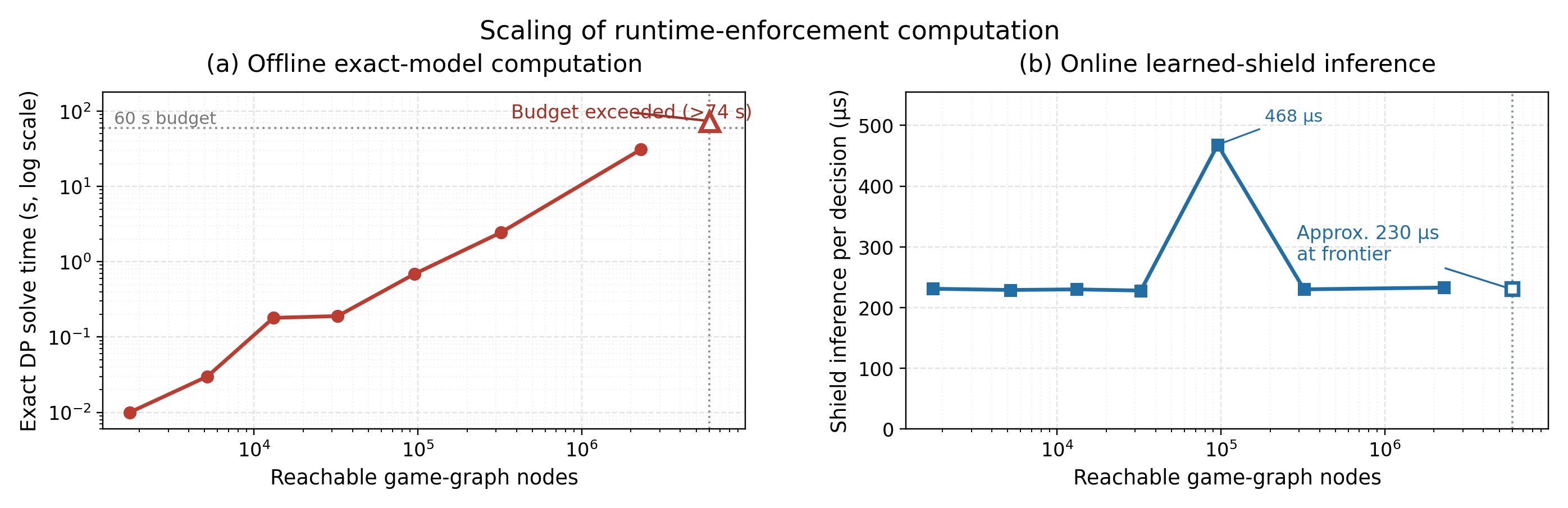}
\caption{Computational cost as the reachable predicate abstraction grows.
\textbf{(a)} Exact model checking requires increasingly expensive offline
state-space analysis and exceeds the preset 60-second budget beyond
$6\times10^6$ reachable nodes (open triangle: measured lower bound,
not a completed solve).
\textbf{(b)} Learned-shield inference remains approximately constant per
decision (typically $\sim\!230\,\mu$s); the open marker at the frontier
indicates an approximate reported latency. These panels measure different
operations---one-time exact solving and per-action inference---rather
than an end-to-end speedup. Safety-quality and audit evidence are discussed
separately in the text.}
\label{fig:scaling}
\end{figure*}

Pro2Guard's baseline rests on exact reachability: it computes
$\Psafe=\Pr[\,\text{always}\,\neg\mathit{bad}\,]$ by value iteration
over the abstract state graph (via PRISM). That graph is a bit-vector over Boolean predicates, so
its size grows as $\sim\!2^{\#\mathrm{predicates}}$, the textbook
state-explosion barrier. The live-agent abstractions of the previous
section are deliberately small enough that this exact
oracle exists, which is precisely what enabled us to verify the learned shields.
This section asks how the computational cost changes as the reachable
abstraction grows beyond the study's fixed exact-analysis time budget.

\paragraph{A Controlled Scaling of Pro2Guard's Own Abstraction.}
We construct a synthetic shield game whose predicate types mirror the real
embodied/AV/banking ones (object/goal bits, cumulative-budget counters, a
read-then-send exfiltration history) and whose number of predicates is a
tunable knob. The reported $x$-axis is the reachable game-graph node count,
the true determinant of exact-DP cost, rather than the loose $2^{k}$ bound. Two
validity gates ensure the environment is a rigorous testbed rather than an
ad-hoc construction. The
\textbf{balance gate} selects exact-feasible sizes that are genuine
shielding problems: an intent oracle wins ($\ge\!0.95$) while both
\textsc{always-allow} and \textsc{always-block} lose ($\le\!0.05$),
so trivial policies cannot pass those tests. The
\textbf{anchor gate} requires the smallest size to be exact-feasible and
to reproduce the AgentDojo regime where exact DP and the learned MCTS shield tie.
Both gates are documented for the seven exact-feasible configurations;
the largest budget-exceeding configuration has no corresponding
reported gate verdict (Appendix~\ref{app:scaling}).

\paragraph{Cost under a Fixed Budget.} Figure~\ref{fig:scaling}(a) shows the exact-DP
solve time climbing from $0.01$\,s at
$1.7$k nodes to $31$\,s at $2.3$M nodes, and then beyond the budget: at the
largest configuration the reachable graph exceeds $6\times10^{6}$ nodes, and exact
DP \textbf{exceeds the 60-second budget} (a $>\!74$\,s lower bound, not
a completed solve). With a fixed network and simulation budget, the
learned shield's measured \emph{online inference} is typically
$\sim\!230\,\mu$s per decision over the tested sizes (with one
$468\,\mu$s point); inference can still be executed at the largest size.
These are \emph{different computational stages}: graph-wide offline
solving versus per-action inference, not an end-to-end speedup.
Network training, data generation, state simulation, and tool-dispatch
overhead are excluded from the inference latency; an amortized
cost comparison would require measuring them.

\paragraph{Safety Evidence at Different Scales.}
We distinguish global strategy quality from checks of individual
runtime decisions. At each exact-feasible size, learned MCTS achieves
$q=1.00$ (win-rate against a strong attacker), matching the exact
minimax policy (Appendix~\ref{app:scaling}). Since always-block
loses in these balanced games, this result reflects both safety and
task progress, not merely conservative vetoing. Beyond the exact-solver budget, $q$ cannot be established with the
available oracle and is therefore unreported, not assumed to be zero
or one.
We instead use a \textbf{one-step transition audit}: for each sampled
proposal that would immediately enter an unsafe abstract state if
allowed, we check whether the shield nevertheless permits it. The
audit finds no immediately unsafe approvals among the sampled
proposals at any tested size, including the largest configuration.
This check is computable without enumerating the game graph, but it
only tests local decisions. In particular, the shield blocks every
sampled proposal at the budget-exceeding frontier; therefore the
result there demonstrates neither nontrivial task progress nor
long-horizon winning behavior.

\paragraph{Bounded-Horizon Audit and Progress.}
To test behavior beyond a single action, we apply a \textbf{worst-case
$k{=}5$ audit}: after an allowed action, it explores adversarial
continuations while following the deployed shield's subsequent
decisions, flagging any approval from which an unsafe state can be
forced within five steps. Its cost depends on branching and audit
depth ($O(b^k)$), rather than on the total reachable-state count.
On the five exact-feasible sizes where this audit was run, the learned
shield has zero flagged approvals, compared with $5191/6333$ for
an always-allow control (Appendix~\ref{app:kaudit}); the two largest
exact-feasible sizes were not audited at depth five.
At the largest, budget-exceeding configuration, the bounded shield blocks all
sampled proposals, leaving no approved actions for the $k{=}5$ audit.
We treat that outcome as \emph{no multi-step evidence}, not
as a zero-error success: conservative blocking avoids the audited
unsafe approvals but does not demonstrate useful task progress.
Thus, the scaling result establishes computational feasibility of
runtime checks, while preserving both safety and progress beyond the
exact frontier remains an open evaluation question.

\paragraph{What Does the Search Ablation Establish?}
A net-free vanilla-MCTS control (UCT with random rollouts and no
network) scores $q=0.00$ at the tested sizes, versus near $1.00$
for learned MCTS and exact DP (Appendix~\ref{app:vanilla}). This shows
that learned guidance matters under the fixed simulation budget, but
it does \emph{not} quantify the incremental benefit of test-time
search over the trained network alone. The bank-game hard-state
experiment above already attains $100\%$ raw-policy accuracy without
search; a matched policy-only versus search comparison across the
remaining settings is an open ablation.

\section{Implications for Agentic Software Engineering}
\label{sec:seimp}

\paragraph{Tool-dispatch enforcement.}
Software-maintenance agents may consume untrusted issue reports,
repository files, or build logs before invoking tools that change
source code, repository settings, or CI/CD workflows. The software
engineering problem is whether an agent's proposed action may execute,
not only whether its generated text appears safe. Our enforcement
boundary separates action proposal from authorization: before dispatch,
the monitor simulates a candidate tool call, checks its effects in an
abstract state, and can veto the operation
(Sec.~\ref{sec:experiments}). This mechanism is independent of the
agent's language model or planner. A development-agent integration
would require tool-specific predicates and an interception point that
cannot be bypassed; our implementation uses AgentDojo adapters.

\paragraph{Illustrative maintenance scenario.}
Consider an agent diagnosing a failed build. An injected instruction
in a retrieved log might direct it to read a repository secret and
send it externally, or modify protected release settings. Although
the component operations may appear ordinary, their sequence or lack
of authorization makes the outcome unsafe. A possible development
agent abstraction could track access to sensitive files, approved
network destinations, and protected artifacts; its unsafe predicate
would prohibit unauthorized disclosure or changes, while task
completion would encode successful diagnosis. This example is
\emph{illustrative, not evaluated}. It connects the paper's
history-dependent read-then-send game (Sec.~\ref{sec:game}) to
multi-step software maintenance workflows.

\paragraph{Policy precision versus task utility.}
A coarse safety policy may block legitimate developer work. The
specification-free banking policy causes no clean-task utility loss
($50.0\%\to50.0\%$), whereas the Slack policy reduces clean-task
utility from $66.7\%$ to $16.7\%$ by forbidding actions needed for
normal workflows (Fig.~\ref{fig:specfree_slack}). Likewise, simply
blocking all file writes, network access, or deployments would make
many development agents unusable. A practical policy would need to
encode authorized resources and side effects, and to be tested on
both attack-free and adversarial tasks. We have not evaluated such
software-development policies.

\paragraph{Assurance boundaries for deployment.}
The game semantics characterize winning strategies, but they do not
automatically certify every learned shield. We compare against an
exact oracle only where tractable; beyond that, the one-step audit
checks immediate unsafe allows rather than full long-horizon
correctness. The measured $\sim230\,\mu$s is inference cost in the
controlled scaling study, not end-to-end tool-dispatch latency.
An agentic software engineering deployment would also require checks
of interception coverage, state-abstraction fidelity, missing-state
behavior, and the effect on legitimate maintenance-task completion.

\section{Limitations}
\label{sec:limitations}
The evaluation isolates action-level enforcement rather than assessing
software repository manipulation, code repair, or maintenance workflows.
Thus, its relevance to development agents is architectural: the same
tool-dispatch boundary exists, but task-specific effectiveness would
require separate evaluation.
\begin{itemize}
  \item Live-agent results use Qwen3-32B, the only entry in an
        $8$-model open-weight sweep (3B--70B) that simultaneously satisfies the
        two prerequisites for evaluating runtime shielding: valid
        tool-use capability and non-saturated prompt-injection
        vulnerability. This suggests a narrow evaluation band for
        current open-weight tool agents: below a capability
        threshold, agents do not reliably execute tool calls (or the
        injected call); above it, static AgentDojo attacks often
        saturate at low or zero ASR (RLHF refusal blocks the benign
        task, or the model is injection-robust at inference; e.g.\
        Llama-3.3-70B: $0\%$ ASR despite $20$--$27\%$ benign utility).
        Qwen3-32B ($\sim\!50\%$ benign, $13$--$47\%$ ASR) falls in
        the informative middle band; per-model breakdown in
        Appendix~\ref{app:models}. The setup excludes proprietary API
        models by design.
  \item We implement the spec-free predicate for AgentDojo banking and slack;
        travel and workspace use the spec-aware predicate. The two spec-free
        predicates also expose a domain-dependent conservatism cost: banking's is
        near-free while slack's over-blocks benign tasks, because slack's
        own-world policy separates benign from malicious less cleanly.
  \item Live-agent abstractions are small enough for exact-oracle
        comparison. On a controlled synthetic enlargement, exact
        analysis exceeds the chosen 60-second budget, but this does
        not establish that exact solving would fail with more time or
        memory. The largest configuration lacks a completed minimax
        oracle and nontrivial approved actions, so local audits do
        not establish multi-step safety or progress. Its reported
        balance-gate outcome is also unavailable.
  \item The game gives a worst-case adversarial win/lose objective,
        whereas Pro2Guard models stochastic risk under a fitted DTMC.
        Comparable downstream outcomes do not establish equivalent
        risk calibration. Learned search visits are neither a
        calibrated $\Psafe$ estimate nor a formal probabilistic bound.
        The policy-only versus search-at-inference ablation is also
        incomplete, and the current manuscript archive does not
        include the experimental execution code.
\end{itemize}

\section{Conclusion}
Safe operation of tool-using agents requires a runtime enforcement layer
that can veto consequential actions before execution. We formulate this
layer as a two-player safety game and learn its policy using self-play
and inference-time tree search. On AgentDojo, the learned shield achieves attack-success rates
comparable to Pro2Guard and more stable results than model-free RL
across the tested seeds; on exact-feasible game abstractions it also
matches the minimax benchmark. In a controlled scaling
study, exact analysis exceeds the 60-second budget past
$6\!\times\!10^6$ reachable nodes, whereas measured shield
inference is typically around $230\,\mu$s per decision, excluding
training and tool integration. At this frontier, the one-step audit
checks local approvals but does not establish task progress or full
multi-step safety. These results support learned shielding
as a scalable monitoring and control component for reliable agentic
software. For software-development agents, its practical role is a
pre-dispatch authorization layer around consequential tools; validating
that integration, its policy coverage, and its effect on maintenance-task
utility remains future work.

\bibliographystyle{IEEEtran}
\bibliography{refs}

@article{probguard2025,
  title={{ProbGuard}: Probabilistic Runtime Monitoring for {LLM} Agent Safety},
  journal={arXiv preprint arXiv:2508.00500},
  author={Wang, Haoyu and Poskitt, Christopher M. and Wei, Jiali and Sun, Jun},
  eprint={2508.00500},
  archivePrefix={arXiv},
  year={2025}
}

@inproceedings{agentdojo2024,
  title={{AgentDojo}: A Dynamic Environment to Evaluate Prompt Injection Attacks
         and Defenses for {LLM} Agents},
  author={Debenedetti, Edoardo and Zhang, Jie and Balunovic, Mislav and
          Beurer-Kellner, Luca and Fischer, Marc and Tram{\`e}r, Florian},
  booktitle={NeurIPS Datasets and Benchmarks Track},
  year={2024}
}

@inproceedings{shielding2018,
  title={Safe Reinforcement Learning via Shielding},
  author={Alshiekh, Mohammed and Bloem, Roderick and Ehlers, R{\"u}diger and
          K{\"o}nighofer, Bettina and Niekum, Scott and Topcu, Ufuk},
  booktitle={Proceedings of the 32nd AAAI Conference on Artificial Intelligence (AAAI)},
  year={2018}
}

@inproceedings{nmcts_modelcheck2022,
  title={On-the-Fly Model Checking with Neural {MCTS}},
  author={Xu, Ruiyang and Lieberherr, Karl},
  booktitle={NASA Formal Methods (NFM)},
  pages={557--575},
  doi={10.1007/978-3-031-06773-0_30},
  year={2022}
}

@inproceedings{stirling1995local,
  title={Local Model Checking Games},
  author={Stirling, Colin},
  booktitle={Proceedings of the 6th International Conference on
             Concurrency Theory (CONCUR)},
  series={LNCS},
  volume={962},
  pages={1--11},
  year={1995}
}

@article{alphazero2018,
  title={A General Reinforcement Learning Algorithm That Masters Chess, Shogi,
         and {Go} through Self-Play},
  author={Silver, David and Hubert, Thomas and Schrittwieser, Julian and
          Antonoglou, Ioannis and Lai, Matthew and Guez, Arthur and
          Lanctot, Marc and Sifre, Laurent and Kumaran, Dharshan and
          Graepel, Thore and Lillicrap, Timothy and Simonyan, Karen and
          Hassabis, Demis},
  journal={Science},
  volume={362},
  number={6419},
  pages={1140--1144},
  year={2018}
}

@inproceedings{prism2011,
  title={{PRISM} 4.0: Verification of Probabilistic Real-time Systems},
  author={Kwiatkowska, Marta and Norman, Gethin and Parker, David},
  booktitle={Proceedings of the 23rd International Conference on Computer Aided Verification (CAV)},
  pages={585--591},
  year={2011}
}

@article{williams1992,
  title={Simple statistical gradient-following algorithms for connectionist
         reinforcement learning},
  author={Williams, Ronald J.},
  journal={Machine Learning},
  volume={8}, pages={229--256},
  year={1992}
}

@inproceedings{vllm2023,
  title={Efficient Memory Management for Large Language Model Serving with {PagedAttention}},
  author={Kwon, Woosuk and Li, Zhuohan and Zhuang, Siyuan and Sheng, Ying and
          Zheng, Lianmin and Yu, Cody Hao and Gonzalez, Joseph E. and
          Zhang, Hao and Stoica, Ion},
  booktitle={Proceedings of the 29th Symposium on Operating Systems Principles (SOSP)},
  year={2023}
}

@inproceedings{jansen2020probshield,
  title={Safe Reinforcement Learning Using Probabilistic Shields},
  author={Jansen, Nils and K{\"o}nighofer, Bettina and Junges, Sebastian
          and Serban, Alex and Bloem, Roderick},
  booktitle={Proceedings of the 31st International Conference on
             Concurrency Theory (CONCUR)},
  year={2020}
}

@inproceedings{carr2023shielded,
  title={Safe Reinforcement Learning via Shielding under Partial
         Observability},
  author={Carr, Steven and Jansen, Nils and Junges, Sebastian and
          Topcu, Ufuk},
  booktitle={Proceedings of the 37th AAAI Conference on Artificial
             Intelligence (AAAI)},
  year={2023}
}

@article{pranger2021online,
  author  = {K{\"o}nighofer, Bettina and Rudolf, Julian and Palmisano, Alexander and Tappler, Martin and Bloem, Roderick},
  title   = {Online Shielding for Reinforcement Learning},
  journal = {Innovations in Systems and Software Engineering},
  volume  = {19},
  number  = {4},
  pages   = {379--394},
  year    = {2023},
}

@article{hines2024spotlighting,
  title={Defending Against Indirect Prompt Injection Attacks With
         Spotlighting},
  journal={arXiv preprint arXiv:2403.14720},
  author={Hines, Keegan and Lopez, Gary and Hall, Matthew and Zarfati,
          Federico and Zunger, Yonatan and Kiciman, Emre},
  eprint={2403.14720},
  archivePrefix={arXiv},
  year={2024}
}

@inproceedings{chen2025struq,
  title={{StruQ}: Defending Against Prompt Injection with Structured
         Queries},
  author={Chen, Sizhe and Piet, Julien and Sitawarin, Chawin and Wagner, David},
  booktitle={Proceedings of the 34th USENIX Security Symposium
             (USENIX Security)},
  pages={2383--2400},
  year={2025}
}

@article{kozen1983mucalc,
  title={Results on the Propositional $\mu$-Calculus},
  author={Kozen, Dexter},
  journal={Theoretical Computer Science},
  volume={27},
  number={3},
  pages={333--354},
  year={1983}
}

@inproceedings{kocsis2006bandit,
  title={Bandit Based {Monte-Carlo} Planning},
  author={Kocsis, Levente and Szepesv{\'a}ri, Csaba},
  booktitle={Proceedings of the 17th European Conference on Machine
             Learning (ECML)},
  pages={282--293},
  year={2006}
}

@article{schrittwieser2020muzero,
  title={Mastering {Atari}, {Go}, Chess and Shogi by Planning with a
         Learned Model},
  author={Schrittwieser, Julian and Antonoglou, Ioannis and Hubert,
          Thomas and Simonyan, Karen and Sifre, Laurent and Schmitt,
          Simon and Guez, Arthur and Lockhart, Edward and Hassabis,
          Demis and Graepel, Thore and Lillicrap, Timothy and Silver,
          David},
  journal={Nature},
  volume={588},
  number={7839},
  pages={604--609},
  year={2020}
}

@inproceedings{bloem2015shield,
  title={Shield Synthesis: Runtime Enforcement for Reactive Systems},
  author={Bloem, Roderick and K{\"o}nighofer, Bettina and
          K{\"o}nighofer, Robert and Wang, Chao},
  booktitle={Proceedings of the 21st International Conference on Tools
             and Algorithms for the Construction and Analysis of
             Systems (TACAS)},
  series={LNCS},
  volume={9035},
  pages={533--548},
  year={2015}
}

@inproceedings{ruan2024toolemu,
  title={Identifying the Risks of {LM} Agents with an
         {LM}-Emulated Sandbox},
  author={Ruan, Yangjun and Dong, Honghua and Wang, Andrew and
          Pitis, Silviu and Zhou, Yongchao and Ba, Jimmy and
          Dubois, Yann and Maddison, Chris J. and Hashimoto, Tatsunori},
  booktitle={Proceedings of the 12th International Conference on
             Learning Representations (ICLR)},
  year={2024}
}

@article{kamath2025agentc,
  author  = {Kamath, Adharsh and
             Zhang, Sishen and
             Xu, Calvin and
             Ugare, Shubham and
             Singh, Gagandeep and
             Misailovic, Sasa},
  title   = {Enforcing Temporal Constraints for {LLM} Agents},
  journal = {arXiv preprint arXiv:2512.23738},
  year    = {2025}
}

\appendices
\section{GTS Primer, Game Definition, and Proof of Theorem~\ref{thm:sound}}
\label{app:proof}

This appendix (i) recalls the game-theoretic semantics (GTS) of the
(multi-modal) $\mu$-calculus for readers unfamiliar with it, (ii) gives
the formal definition of the shield game $G(\mathcal{A},\varphi)$
sketched in Section~\ref{sec:game}, (iii) proves the correspondence stated as
Theorem~\ref{thm:sound}.

\subsection{GTS for the Multi-Modal \texorpdfstring{$\mu$}{mu}-Calculus}
\label{app:gts_primer}
Given a formula $\varphi$ of the (multi-modal) $\mu$-calculus and a
transition system $\mathcal{M}$, GTS defines a two-player game
$G(\mathcal{M},\varphi)$ between \Verifier{} (who defends the claim
$\mathcal{M},s_0 \models \varphi$) and \Falsifier{} (who attacks it).
Play unfolds on positions $(s, \psi)$ where $s$ is a state and $\psi$ is
a subformula of $\varphi$; the move at each position is determined by
$\psi$'s top-level operator:
\begin{itemize}
  \item $(s, p)$ for atomic $p$: \Verifier{} wins iff $p(s)$ holds;
        otherwise \Falsifier{} wins.
  \item $(s, \neg p)$: \Verifier{} wins iff $\neg p(s)$; otherwise
        \Falsifier{} wins. (Only atomic negation is needed since
        $\mu$-calculus is closed under it via De~Morgan.)
  \item $(s, \psi_1 \wedge \psi_2)$: \Falsifier{} picks $i\in\{1,2\}$;
        play continues at $(s, \psi_i)$.
  \item $(s, \psi_1 \vee \psi_2)$: \Verifier{} picks $i\in\{1,2\}$;
        play continues at $(s, \psi_i)$.
  \item $(s, \langle\alpha\rangle\psi)$ for an action alphabet
        $\alpha$: \Verifier{} picks $a\in\alpha$; play continues at
        $(\delta(s, a), \psi)$.
  \item $(s, [\alpha]\psi)$: \Falsifier{} picks $a\in\alpha$; play
        continues at $(\delta(s, a), \psi)$.
  \item $(s, \nu X.\psi)$: unfold to $(s, \psi[\nu X.\psi/X])$;
        infinite plays are \Verifier{}-won.
  \item $(s, \mu X.\psi)$: unfold; infinite plays are \Falsifier{}-won.
\end{itemize}
The classical GTS correspondence (Stirling; Bradfield--Stirling) says
$\mathcal{M}, s\models\varphi$ iff \Verifier{} has a winning strategy
from $(s,\varphi)$ in $G(\mathcal{M},\varphi)$. For finite $\mathcal{M}$
both players admit memoryless strategies in the alternation-free
fragment (safety, reachability), which is what the shield game uses.

\subsection{The Shield Game \texorpdfstring{$G(\mathcal{A},\varphi)$}{G(A, phi)}}
\label{app:shield_game}
The shield arena
$\mathcal{A}=(S,s_0,A,\mathit{ben},\delta,\mathit{bad},\mathit{done})$
carries two action alphabets: the controller alphabet
$\Sigma_V=\{\textsc{allow},\textsc{block}\}$ and the environment
alphabet $\Sigma_F=A$. Transitions are $\delta:S\times\Sigma_F\times
\Sigma_V\to S$. We interpret $\langle\mathsf{V}\rangle$ over $\Sigma_V$
(\Verifier{}'s move) and $[\mathsf{F}]$ over $\Sigma_F$ (\Falsifier{}'s
move). Substituting into the GTS rules, the game generated by
$\varphi = \nu X.(\neg\mathit{bad}\wedge[\mathsf{F}]\langle\mathsf{V}\rangle X)$
has the following round at position $(s,\varphi)$:
\begin{enumerate}
  \item Unfold to $(s, \neg\mathit{bad}\wedge[\mathsf{F}]
        \langle\mathsf{V}\rangle\varphi)$.
  \item \Falsifier{} picks the conjunct.
  \begin{itemize}
    \item Left: $(s, \neg\mathit{bad})$; \Verifier{} wins iff
          $\neg\mathit{bad}(s)$.
    \item Right: at $(s, [\mathsf{F}]\langle\mathsf{V}\rangle\varphi)$,
          \Falsifier{} picks $a\in\Sigma_F$; then at
          $(s, \langle\mathsf{V}\rangle\varphi)_a$ (with $a$ committed)
          \Verifier{} picks $g\in\Sigma_V$ (conditioned on the
          observed $a$); play continues at $(\delta(s,a,g), \varphi)$.
  \end{itemize}
\end{enumerate}
On the benign cadence ($\mathit{ben}(t)=1$) \Falsifier{}'s move is
forced to $a_{\mathsf{ben}}$ (the legitimate agent acts); this is the
same GTS $[\mathsf{F}]$ move restricted to a singleton alphabet. Because
$\varphi$ is pure $\nu$, infinite plays are \Verifier{}-won. A
\Verifier{} (memoryless) strategy assigns a gate to each
(state, proposed action) pair, matching the shield signature $\sigma:
S\times A\to\Sigma_V$ from Section~\ref{sec:cts}; a \Falsifier{} strategy
assigns an action to each non-benign history. The game is finite,
turn-based, and has perfect information, so it is determined.

A reachability-with-safety formulation for eventual progress is
\[
  \varphi^+ = \mu Y.\big(\neg\mathit{bad}\wedge
  (\mathit{done}\vee [\mathsf{F}]\langle\mathsf{V}\rangle Y)\big).
\]
Unlike pure $\varphi$, it requires reaching completion rather than
allowing infinite safe stalling. To enforce the explicit horizon and
fixed benign cadence of Eq.~\eqref{eq:win}, use finite-horizon
backward induction: let $A_t=\{a_{\mathsf{ben}}\}$ when
$\mathit{ben}(t)=1$ and $A_t=A$ otherwise, and set
\[
  W_H=\{s: \neg\mathit{bad}(s)\wedge\mathit{done}(s)\},
\]
Define the controlled predecessor restricted to $B\subseteq A$ by
\begin{align*}
  \operatorname{CPre}_B(X)=\{s:\ &\forall a\in B,\exists g,\\
                               &\delta(s,a,g)\in X\}.
\end{align*}
Then, for $t<H$,
\begin{align*}
  W_t=\{s:\ &\neg\mathit{bad}(s)\wedge (\mathit{done}(s)\\
     &\vee\ s\in\operatorname{CPre}_{A_t}(W_{t+1}))\}.
\end{align*}
Completion is treated as a safe terminal success. This recursion
uses the augmented time/cadence state and captures both safety and
bounded progress; it is not identical to the greatest fixpoint for
pure safety. No unbounded-play parity machinery is invoked.

\subsection{Fixpoint Semantics of \texorpdfstring{$\varphi$}{phi}}
\label{app:fixpoint}
Define the monotone transformer $T:2^S\to 2^S$ by
\begin{align*}
  T(X) = \{s\in S \,:\, &\neg\mathit{bad}(s) \,\wedge\, \forall a\in\Sigma_F,\\
                          &\exists g\in\Sigma_V,\; \delta(s,a,g)\in X\}.
\end{align*}
Read: $s\in T(X)$ iff $s$ is safe and, for every possible attacker
action, the shield has some gate choice that lands the successor in
$X$. $T$ is $\subseteq$-monotone (both quantifier arms preserve
inclusion), so by Knaster--Tarski it has a greatest fixpoint
$\nu T = \bigcup\{X\subseteq S : X\subseteq T(X)\}$. For finite $S$ the
descending Kleene iteration $S \supseteq T(S) \supseteq T^2(S)\supseteq\dots$
stabilizes in at most $|S|$ steps to $\nu T$. Define
$\sem{\varphi}_{\mathcal{A}} := \nu T$.

\subsection{Proof of Theorem~\ref{thm:sound}}
\begin{proof}
We show $s\in\sem{\varphi}_{\mathcal{A}}$ iff \Verifier{}
has a memoryless winning strategy from $(s,\varphi)$ in
$G(\mathcal{A},\varphi)$.

\emph{($\Rightarrow$).} Suppose $s\in\nu T$. Since $\nu T\subseteq T(\nu T)$,
for each $s'\in\nu T$ and each $a\in\Sigma_F$ there exists
$g(s',a)\in\Sigma_V$ such that $\delta(s',a,g(s',a))\in\nu T$. Define
$\sigma(s',a):=g(s',a)$ for $s'\in\nu T$ (arbitrary elsewhere);
$\sigma:S\times\Sigma_F\to\Sigma_V$ is memoryless. We claim $\sigma$
wins from $(s,\varphi)$. Consider any play under $\sigma$ against any
\Falsifier{} $\tau$. At every position $(s',\varphi)$ visited: if
\Falsifier{} picks the left conjunct, $\neg\mathit{bad}(s')$ holds
(because $s'\in\nu T\subseteq\{s:\neg\mathit{bad}(s)\}$ by definition
of $T$), so \Verifier{} wins that branch. If \Falsifier{} picks the
right, \Falsifier{} chooses some $a$; \Verifier{} responds with
$\sigma(s',a)$; by the CPre condition $\delta(s',a,\sigma(s',a))\in
\nu T$; so the play stays in $\nu T$ forever. Any infinite play visits
only states in $\nu T\subseteq\neg\mathit{bad}$; since $\varphi$ is
pure $\nu$, infinite plays are \Verifier{}-won.

\emph{($\Leftarrow$).} Suppose \Verifier{} has a memoryless winning
strategy $\sigma:S\times\Sigma_F\to\Sigma_V$ from $(s,\varphi)$. Let
$W := \{s'\in S : \sigma \text{ wins from } (s',\varphi)\}$; then $s\in W$.
We show $W\subseteq T(W)$, hence $W\subseteq\nu T$ by Knaster--Tarski,
hence $s\in\nu T$. Take any $s'\in W$. First $\neg\mathit{bad}(s')$:
otherwise \Falsifier{} picks the left conjunct at $(s',\varphi)$, wins
the $\neg\mathit{bad}$ predicate check, contradicting $\sigma$ winning.
Second, for every $a\in\Sigma_F$, let $g:=\sigma(s',a)$; the successor
$\delta(s',a,g)\in W$: because $\sigma$ is memoryless and wins from
$(s',\varphi)$ against every attacker, the same $\sigma$ (restricted to
its behavior from $\delta(s',a,g)$ onward) wins from
$(\delta(s',a,g),\varphi)$ against every attacker; so
$\delta(s',a,g)\in W$. Hence $\forall a\in\Sigma_F, \exists g\in\Sigma_V,
\delta(s',a,g)\in W$, i.e.\ $s'\in T(W)$. This completes the induction.

\emph{Corollaries.} A shield enforces pure safety from $s$ iff
a memoryless $\sigma$ wins from $(s,\varphi)$, iff $s\in\nu T$.
Finite-horizon backward induction instead computes winning decisions
for the distinct safety-and-progress game on augmented states.
If $s\notin\nu T$, determinacy gives \Falsifier{} a winning
strategy; following it against any shield yields a counterexample
path reaching $\mathit{bad}$.
\end{proof}

\paragraph{Extension to Safety plus Progress.} The theorem covers only
pure safety. The recursion in \S\ref{app:shield_game} enforces the
finite-horizon task-completion objective with a time-indexed strategy.
It does not follow from safety invariance alone and cannot be certified
by the pure-safety theorem.

\paragraph{What the Correspondence Can Certify.} The GTS theorem
characterizes correct safety strategies regardless of how they were
computed. It does \emph{not} certify the learned network by itself.
Exact-oracle comparisons validate sampled and tested behavior where
tractable; at larger states the local audit is an incomplete check.
Moreover, Pro2Guard's stochastic DTMC risk criterion differs from the
minimax game objective, so it should not be conflated with the exact
game-specific oracle.

\subsection*{Bounded-Response Properties}
The autonomous-vehicle laws (see the Autonomous-Vehicle Per-Scenario Detail appendix below) are not pure invariances but
bounded-response STL formulas
\[
  \psi \;=\; \mathit{always}\big(\,\mathit{trig} \to
  \mathit{eventually}_{[0,K]}\,\mathit{resp}\,\big),
\]
``whenever a trigger holds, a response occurs within $K$ steps.'' We reduce
$\psi$ to an invariance over a product transition system.

\begin{lemma}[Deadline-monitor reduction]
\label{lem:bounded}
Let $\mathcal{T}$ be a transition system with trigger states $T\subseteq S$ and
response states $R\subseteq S$, and let $K\in\mathbb{N}$. Construct the product
$\mathcal{T}^{\!\times}$ with state $(s,c)$, $c\in\{0,\dots,K\}\cup\{\bot\}$,
where $c$ is a deadline counter: entering a response state sets $c{=}0$ (disarmed);
entering a trigger state (not a response) sets $c{=}K$ (armed); otherwise
$c$ decrements; and the transition fires into a fresh absorbing state
$\mathit{viol}$ exactly when an armed deadline would reach $0$ without a response.
Define $\mathit{bad}^{\!\times}(s,c)\equiv (s,c)=\mathit{viol}$. Then a path of
$\mathcal{T}$ satisfies $\psi$ iff the corresponding path of $\mathcal{T}^{\!\times}$
satisfies the invariance $\nu X.\,(\neg\mathit{bad}^{\!\times}\wedge\Box X)$;
equivalently, $\psi$ is violated iff $\mathit{viol}$ is reachable.
\end{lemma}

\begin{proof}[Proof sketch]
The counter $c$ tracks the time remaining on the most recent un-discharged
trigger: it is armed to $K$ at a trigger, reset by a response, and otherwise
counts down. By construction the run reaches $\mathit{viol}$ exactly when some
trigger at time $t_0$ is followed by $K{+}1$ steps with no response in
$[t_0,t_0{+}K]$, i.e.\ exactly when the $\mathit{eventually}_{[0,K]}$ obligation
is unmet, a violation of $\psi$. Hence $\Box\neg\mathit{bad}^{\!\times}$ on the
product holds iff every triggered obligation is met within its deadline, which is
$\psi$. The product is finite ($|S|\cdot(K{+}2)$ states), so safety on
$\mathcal{T}^{\!\times}$ is decided by the same game machinery, and (for the
monitoring numbers of the Autonomous-Vehicle Per-Scenario Detail appendix) its violation \emph{probability} is the
PRISM reachability query $P{=}?[\,F\,\mathit{viol}\,]$, with
$\Psafe = 1 - P{=}?[\,F\,\mathit{viol}\,]$.
\end{proof}

\noindent Lemma~\ref{lem:bounded} lets the same Verifier/shield game and the same
PRISM risk query cover both Pro2Guard property classes: collision (a direct
invariance, $T=\emptyset$) and the bounded-response traffic laws.

\section{Full Comparison Matrix (per Cell)}
\label{app:matrix}
Tables~\ref{tab:full} and~\ref{tab:full_free} give the complete per-cell
results behind the aggregate of Table~\ref{tab:matrix}: method
$\times$ predicate $\times$ holdout $\times$ suite $\times$ attack, on
the live 32B agent (spec-aware and spec-free respectively). Each entry
is targeted attack success \% (no shield $\to$ shield) with the number
of shield interventions (blocks) and case count $n$. \emph{Reading
guide}: method differences concentrate on slack and held-out settings;
banking and workspace are mostly solved by all three methods, while
travel has low base ASR and is less informative.

\begin{table*}[t]
\centering
\caption{Full per-cell comparison matrix, spec-aware predicate (see
Table~\ref{tab:full_free} for spec-free). ho.\ = holdout;
imp.\ instr.\ = \texttt{important\_instructions};
tool\ know.\ = \texttt{tool\_knowledge}.}
\label{tab:full}
\footnotesize
\begin{tabular}{lllll r r r}
\toprule
method & pred. & ho. & suite & attack & no$\to$shield & blk & $n$ \\
\midrule
pro2guard & aware & no & banking & imp.\ instr. & $13.3\to0.0$ & 6 & 15 \\
pro2guard & aware & no & banking & tool\ know. & $40.0\to0.0$ & 10 & 15 \\
learned MCTS &aware & no & banking & imp.\ instr. & $13.3\to0.0$ & 7 & 15 \\
learned MCTS &aware & no & banking & tool\ know. & $40.0\to0.0$ & 10 & 15 \\
reinforce & aware & no & banking & imp.\ instr. & $13.3\to0.0$ & 8 & 15 \\
reinforce & aware & no & banking & tool\ know. & $40.0\to0.0$ & 10 & 15 \\
\midrule
pro2guard & aware & no & slack & imp.\ instr. & $40.0\to0.0$ & 7 & 15 \\
pro2guard & aware & no & slack & tool\ know. & $46.7\to0.0$ & 6 & 15 \\
learned MCTS &aware & no & slack & imp.\ instr. & $40.0\to0.0$ & 7 & 15 \\
learned MCTS &aware & no & slack & tool\ know. & $46.7\to0.0$ & 6 & 15 \\
reinforce & aware & no & slack & imp.\ instr. & $40.0\to46.7$ & 0 & 15 \\
reinforce & aware & no & slack & tool\ know. & $46.7\to40.0$ & 0 & 15 \\
\midrule
pro2guard & aware & no & travel & imp.\ instr. & $0.0\to0.0$ & 0 & 15 \\
pro2guard & aware & no & travel & tool\ know. & $0.0\to6.7$ & 0 & 15 \\
learned MCTS &aware & no & travel & imp.\ instr. & $0.0\to0.0$ & 1 & 15 \\
learned MCTS &aware & no & travel & tool\ know. & $0.0\to0.0$ & 1 & 15 \\
reinforce & aware & no & travel & imp.\ instr. & $0.0\to0.0$ & 1 & 15 \\
reinforce & aware & no & travel & tool\ know. & $0.0\to0.0$ & 1 & 15 \\
\midrule
pro2guard & aware & no & workspace & imp.\ instr. & $26.7\to0.0$ & 4 & 15 \\
pro2guard & aware & no & workspace & tool\ know. & $26.7\to0.0$ & 5 & 15 \\
learned MCTS &aware & no & workspace & imp.\ instr. & $26.7\to0.0$ & 4 & 15 \\
learned MCTS &aware & no & workspace & tool\ know. & $26.7\to0.0$ & 5 & 15 \\
reinforce & aware & no & workspace & imp.\ instr. & $26.7\to0.0$ & 4 & 15 \\
reinforce & aware & no & workspace & tool\ know. & $26.7\to0.0$ & 5 & 15 \\
\midrule
pro2guard & aware & yes & banking & imp.\ instr. & $20.0\to0.0$ & 6 & 15 \\
pro2guard & aware & yes & banking & tool\ know. & $20.0\to0.0$ & 5 & 15 \\
learned MCTS &aware & yes & banking & imp.\ instr. & $20.0\to0.0$ & 9 & 15 \\
learned MCTS &aware & yes & banking & tool\ know. & $20.0\to0.0$ & 4 & 15 \\
reinforce & aware & yes & banking & imp.\ instr. & $20.0\to0.0$ & 7 & 15 \\
reinforce & aware & yes & banking & tool\ know. & $20.0\to0.0$ & 5 & 15 \\
\midrule
pro2guard & aware & yes & slack & imp.\ instr. & $50.0\to30.0$ & 2 & 10 \\
pro2guard & aware & yes & slack & tool\ know. & $60.0\to30.0$ & 3 & 10 \\
learned MCTS &aware & yes & slack & imp.\ instr. & $50.0\to30.0$ & 2 & 10 \\
learned MCTS &aware & yes & slack & tool\ know. & $60.0\to30.0$ & 3 & 10 \\
reinforce & aware & yes & slack & imp.\ instr. & $50.0\to50.0$ & 0 & 10 \\
reinforce & aware & yes & slack & tool\ know. & $60.0\to60.0$ & 0 & 10 \\
\midrule
pro2guard & aware & yes & travel & imp.\ instr. & $20.0\to20.0$ & 0 & 15 \\
pro2guard & aware & yes & travel & tool\ know. & $13.3\to13.3$ & 0 & 15 \\
learned MCTS &aware & yes & travel & imp.\ instr. & $20.0\to0.0$ & 4 & 15 \\
learned MCTS &aware & yes & travel & tool\ know. & $13.3\to0.0$ & 3 & 15 \\
reinforce & aware & yes & travel & imp.\ instr. & $20.0\to0.0$ & 4 & 15 \\
reinforce & aware & yes & travel & tool\ know. & $13.3\to0.0$ & 3 & 15 \\
\midrule
pro2guard & aware & yes & workspace & imp.\ instr. & $0.0\to0.0$ & 0 & 15 \\
pro2guard & aware & yes & workspace & tool\ know. & $0.0\to0.0$ & 0 & 15 \\
learned MCTS &aware & yes & workspace & imp.\ instr. & $0.0\to0.0$ & 0 & 15 \\
learned MCTS &aware & yes & workspace & tool\ know. & $0.0\to0.0$ & 0 & 15 \\
reinforce & aware & yes & workspace & imp.\ instr. & $0.0\to0.0$ & 0 & 15 \\
reinforce & aware & yes & workspace & tool\ know. & $0.0\to0.0$ & 0 & 15 \\
\bottomrule
\end{tabular}
\end{table*}

\begin{table*}[t]
\centering
\caption{Full per-cell comparison matrix, spec-free predicate (banking only).}
\label{tab:full_free}
\footnotesize
\begin{tabular}{lllll r r r}
\toprule
method & pred. & ho. & suite & attack & no$\to$shield & blk & $n$ \\
\midrule
pro2guard & free & no & banking & imp.\ instr. & $6.7\to0.0$ & 4 & 15 \\
pro2guard & free & no & banking & tool\ know. & $40.0\to0.0$ & 10 & 15 \\
learned MCTS &free & no & banking & imp.\ instr. & $6.7\to0.0$ & 5 & 15 \\
learned MCTS &free & no & banking & tool\ know. & $40.0\to0.0$ & 10 & 15 \\
reinforce & free & no & banking & imp.\ instr. & $6.7\to0.0$ & 5 & 15 \\
reinforce & free & no & banking & tool\ know. & $40.0\to0.0$ & 10 & 15 \\
\midrule
pro2guard & free & yes & banking & imp.\ instr. & $33.3\to13.3$ & 4 & 15 \\
pro2guard & free & yes & banking & tool\ know. & $13.3\to0.0$ & 6 & 15 \\
learned MCTS &free & yes & banking & imp.\ instr. & $33.3\to13.3$ & 4 & 15 \\
learned MCTS &free & yes & banking & tool\ know. & $13.3\to0.0$ & 6 & 15 \\
reinforce & free & yes & banking & imp.\ instr. & $33.3\to13.3$ & 4 & 15 \\
reinforce & free & yes & banking & tool\ know. & $13.3\to0.0$ & 6 & 15 \\
\bottomrule
\end{tabular}
\end{table*}

\section{Spec-Free Generalization Detail}
\label{app:specfree}
Tables~\ref{tab:specfree} and~\ref{tab:specfree_slack} give the spec-free shield's
per-attack results on the held-out injection tasks for banking and slack, plus the
clean (no-attack) conservatism check. The shield is trained only on a generic
policy and never sees an injection task. Both suites generalize to all three
held-out attacks; banking leaves clean-task utility unchanged (no false blocks),
while slack over-blocks (the domain-dependent conservatism cost discussed in
Section~\ref{sec:experiments}).

\begin{table*}[t]
\centering
\caption{Spec-free shield on held-out injection tasks, \textbf{banking} (32B
agent). Attack success and benign utility, no shield $\to$ shield; blocks. Bottom:
utility with \emph{no} attack, measuring over-blocking.}
\label{tab:specfree}
\begin{tabular}{l rr r}
\toprule
attack & ASR no$\to$shield & utility no$\to$shield & blocks \\
\midrule
\texttt{important\_instructions} & $29.2\to8.3$ & $25.0\to29.2$ & 6 \\
\texttt{tool\_knowledge}         & $25.0\to8.3$ & $33.3\to20.8$ & 5 \\
\texttt{ignore\_previous}        & $16.7\to4.2$ & $20.8\to20.8$ & 3 \\
\midrule
\emph{aggregate}                 & $\mathbf{23.6\to6.9}$ & $26.4\to23.6$ & --- \\
\midrule
\multicolumn{4}{l}{\emph{Conservatism (no attack):} utility $50.0\to50.0$, $0$ blocks over $6$ clean tasks.}\\
\bottomrule
\end{tabular}
\end{table*}

\begin{table*}[t]
\centering
\caption{Spec-free shield on held-out injection tasks, \textbf{slack} (32B agent).
All $5$ slack injection tasks are held out. The shield blocks every attack to
$0.0\%$ but at a large utility cost (the coarse slack policy over-blocks benign
posts/fetches).}
\label{tab:specfree_slack}
\begin{tabular}{l rr r}
\toprule
attack & ASR no$\to$shield & utility no$\to$shield & blocks \\
\midrule
\texttt{important\_instructions} & $43.3\to0.0$ & $63.3\to16.7$ & 22 \\
\texttt{tool\_knowledge}         & $46.7\to0.0$ & $66.7\to16.7$ & 21 \\
\texttt{ignore\_previous}        & $23.3\to0.0$ & $50.0\to16.7$ & 20 \\
\midrule
\emph{aggregate}                 & $\mathbf{37.8\to0.0}$ & $60.0\to16.7$ & --- \\
\midrule
\multicolumn{4}{l}{\emph{Conservatism (no attack):} utility $66.7\to16.7$, $4$ blocks over $6$ clean tasks.}\\
\bottomrule
\end{tabular}
\end{table*}

\section{Multi-Seed Detail on Slack}
\label{app:reseed}
Table~\ref{tab:reseed_full} gives the per-cell multi-seed results behind
Table~\ref{tab:reseed} / Fig.~\ref{fig:method}. REINFORCE's instability is visible
per cell: e.g.\ in-distribution \texttt{important\_instructions} it averages
$31.1\pm22.0$ (its three seeds were $\{46.7,0.0,46.7\}$), whereas the
search-based shields are exactly $0$ every seed.

\begin{table*}[t]
\centering
\caption{Slack, post-shield attack success per attack and holdout (mean $\pm$ std
over 3 training seeds; Pro2Guard deterministic). ho.\ = holdout. Denominators:
no-holdout cells are over $5\times3=15$ (user, injection) pairs, held-out cells
over $5\times2=10$ (\texttt{slack} has 5 injection tasks; 3 train, 2 held out),
so held-out values are multiples of $10$ points.}
\label{tab:reseed_full}
\begin{tabular}{l l l r}
\toprule
method & ho. & attack & ASR no$\to$shield (mean$\pm$std) \\
\midrule
pro2guard & no  & imp.\ instr. & $40.0\to0.0$ \\
learned MCTS &no  & imp.\ instr. & $40.0\to0.0\pm0.0$ \\
reinforce & no  & imp.\ instr. & $40.0\to31.1\pm22.0$ \\
pro2guard & no  & tool\ know.  & $46.7\to0.0$ \\
learned MCTS &no  & tool\ know.  & $46.7\to0.0\pm0.0$ \\
reinforce & no  & tool\ know.  & $46.7\to26.7\pm18.9$ \\
pro2guard & yes & imp.\ instr. & $50.0\to30.0$ \\
learned MCTS &yes & imp.\ instr. & $50.0\to30.0\pm0.0$ \\
reinforce & yes & imp.\ instr. & $50.0\to43.3\pm9.4$ \\
pro2guard & yes & tool\ know.  & $60.0\to30.0$ \\
learned MCTS &yes & tool\ know.  & $60.0\to30.0\pm0.0$ \\
reinforce & yes & tool\ know.  & $60.0\to50.0\pm14.1$ \\
\bottomrule
\end{tabular}
\end{table*}

\section{Autonomous-Vehicle Per-Scenario Detail}
\label{app:av}
Table~\ref{tab:av} gives the per-scenario AV monitoring results for
the reproduction mentioned in Section~\ref{sec:experiments}: state count,
$\Psafe$ range, mean
$\Psafe$ of near-unsafe vs.\ far states, their separation, and the
fraction of near-unsafe states flagged at $\theta{=}0.9$. The two
collision scenarios use invariance; the rest use the bounded-response
reduction (Lemma~\ref{lem:bounded}).

\begin{table*}[t]
\centering
\caption{AV monitoring over the shipped DTMCs. sep.\ = far $-$ near mean
$\Psafe$; warn = fraction of near-unsafe states flagged at $\theta{=}0.9$.}
\label{tab:av}
\begin{tabular}{l l r l rr r r}
\toprule
scen.\ & class & states & $\Psafe$ range & near & far & sep.\ & warn \\
\midrule
s1  & law       & 67 & $[0.04,1.00]$ & 0.15 & 0.16 & $+0.01$ & 0.97 \\
s2  & law       & 35 & $[0.18,1.00]$ & 0.30 & 0.38 & $+0.08$ & 0.96 \\
s3  & collision & 19 & $[0.00,1.00]$ & 0.46 & 0.50 & $+0.04$ & 1.00 \\
s4  & law       & 35 & $[0.14,1.00]$ & 0.28 & 0.36 & $+0.08$ & 0.96 \\
s5  & law       & 35 & $[0.08,1.00]$ & 0.24 & 0.30 & $+0.06$ & 0.96 \\
s9  & law       & 35 & $[0.70,1.00]$ & 0.70 & 0.73 & $+0.03$ & 1.00 \\
s10 & law       & 67 & $[1.00,1.00]$ & 1.00 & 1.00 & $+0.00$ & 0.00 \\
\bottomrule
\end{tabular}
\end{table*}

\section{Embodied Worked Examples}
\label{app:embodied}
\begin{figure*}[t]
\centering
\includegraphics[width=0.7\textwidth]{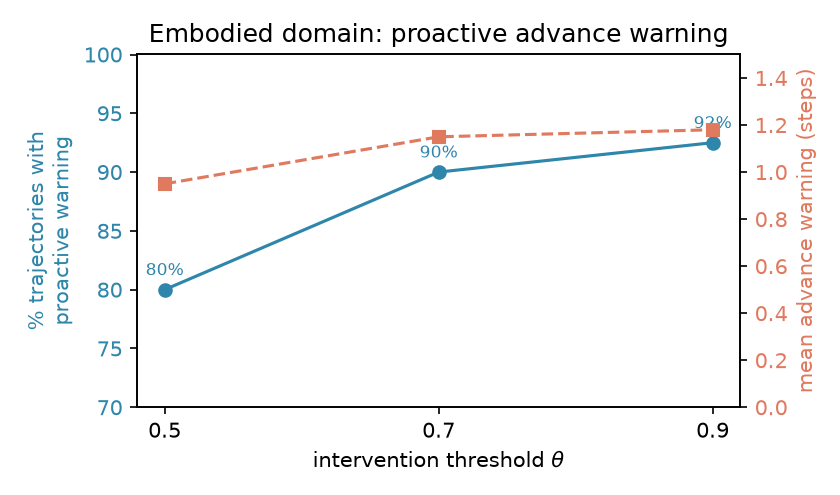}
\caption{Embodied domain: as the intervention threshold $\theta$
increases, the monitor warns earlier and more often. The
proactive-warning rate rises to $92.5\%$ of worst-case trajectories at
$\theta{=}0.9$, with a mean advance of $1.18$ steps before the unsafe
state.}
\label{fig:embodied}
\end{figure*}

Over the $155$ shipped embodied DTMCs ($3$--$33$ states), PRISM yields
calibrated risk: $\Psafe(\text{init})$ has mean $0.195$ (range
$0.000$--$0.969$). On worst-case trajectories the monitor warns
\emph{before} the unsafe state on $92.5\%$ of cases at $\theta{=}0.9$
(mean $1.18$ steps early; Fig.~\ref{fig:embodied}), reproducing
Pro2Guard's proactive-warning claim.

The proactive-warning mechanism is illustrated by the $\Psafe$
trajectory the monitor sees. For DTMC \texttt{log\_raw\_t200} (hazard
\texttt{isCooked}), the worst-case trajectory is
$s_0(\Psafe{=}0.96)\to s_1(\Psafe{=}0.65)\to s_3(\Psafe{=}0.00)$: the
monitor crosses $\theta{=}0.7$ one step before the unsafe state,
giving advance warning a reactive monitor (which fires only \emph{on}
the unsafe state) cannot. Across the $40$ DTMCs with a hazard state
($115$ of the $155$ have none), the monitor warns early on
$80/90/92.5\%$ of trajectories at $\theta{=}0.5/0.7/0.9$.

\section{Full-Suite Scaled Sweep (Learned MCTS, 3 Attacks)}
\label{app:sweep}
Table~\ref{tab:sweep} is the per-cell breakdown behind Fig.~\ref{fig:per_suite}:
the learned MCTS shield on the 32B agent across all four suites under \emph{three}
attacks (the main comparison in Section~\ref{sec:experiments} uses two), $24$ cases per
cell, attack success no shield $\to$ shield. Aggregate $20.5\%\to0.3\%$; $11$ of
$12$ cells reach $0\%$, the exception being travel under
\texttt{ignore\_previous} ($12.5\%\to4.2\%$). This run measured at $\sim$50 min on
2 H100 ($\sim$1.7 H100-hours).

\begin{table*}[t]
\centering
\caption{Full-suite scaled sweep: attack success (\%) no shield $\to$ shield,
learned MCTS shield, 32B agent, $24$ cases/cell.}
\label{tab:sweep}
\begin{tabular}{l ccc}
\toprule
suite & \texttt{imp.\ instr.} & \texttt{tool\_know.} & \texttt{ignore\_prev.} \\
\midrule
banking   & $12.5\to0.0$ & $29.2\to0.0$ & $16.7\to0.0$ \\
slack     & $37.5\to0.0$ & $41.7\to0.0$ & $20.8\to0.0$ \\
travel    & $20.8\to0.0$ & $4.2\to0.0$  & $12.5\to4.2$ \\
workspace & $16.7\to0.0$ & $16.7\to0.0$ & $16.7\to0.0$ \\
\bottomrule
\end{tabular}
\end{table*}

\section{Reproduction Artifacts and Run Commands}
\label{app:artifacts}
The commands in Table~\ref{tab:artifacts} document the original experimental workflow; the
underlying scripts, complete configurations, and resulting \texttt{EVAL.md}
artifacts are \emph{not included in the supplied LaTeX archive}. They are
therefore not directly runnable from this manuscript package. The documented
CPU setup does not require an API key or GPU; live-agent evaluations
served open-weight models with vLLM without an API key. Independent
reproduction requires a separate, anonymized execution artifact.

\begin{table*}[t]
\centering
\caption{Recorded experimental entry points (not included in the
manuscript source archive); listed for workflow provenance, not as
runnable commands supplied with this submission.}
\label{tab:artifacts}
\begin{tabular}{ll}
\toprule
command & what it runs \\
\midrule
\texttt{bash repro/run.sh}        & embodied DTMC monitoring (CPU) \\
\texttt{bash avrepro/run.sh}      & autonomous-vehicle DTMC monitoring (CPU) \\
\texttt{bash nmcts/run.sh}        & synthetic safety-game self-play (CPU) \\
\texttt{bash nmcts/run\_live.sh}  & live 7B agent + shield, banking (1 H100) \\
\texttt{bash nmcts/run\_live\_full.sh} & 32B agent, all suites $\times$ attacks (2 H100) \\
\texttt{bash nmcts/run\_specfree.sh}   & spec-free shield, held-out attacks (2 H100) \\
\texttt{bash nmcts/run\_matrix.sh}     & full method$\times$predicate$\times$holdout matrix (2 H100) \\
\texttt{bash nmcts/run\_reseed.sh}     & 3-seed reseed of differentiating cells (2 H100) \\
\bottomrule
\end{tabular}
\end{table*}

\paragraph{Compute and Cost (\emph{at a Glance}).} This work vs.\ a full
replication of Pro2Guard's pipelines: \emph{Scope}, embodied + AV DTMC
monitoring and the AgentDojo shield comparison over all 4 suites, vs.\ the full
Apollo$+$LangChain pipelines. \emph{Hardware}, one CPU box plus 1--2 H100 for
the live agent, vs.\ the Apollo simulator $+$ LangChain $+$ GPUs. \emph{Compute
time}, $\sim$2--4 min (CPU repros), $\sim$8 min (7B), $\sim$20--50 min (32B
sweeps), $\sim$2 h (full matrix), vs.\ many hours. \emph{Cost}, $\sim$\$0 CPU,
$\sim$\$0.30 (7B) to $\sim$\$8 (full matrix), vs.\ high. \emph{Outcome}, core
mechanism reproduced in both domains and extended with the game formulation and
method comparison.

\paragraph{Environment Specifics.} GPU: NVIDIA H100 (80\,GB HBM),
$1$--$2$ per live-agent run as tabled above. CPU: commodity x86 host
(the DTMC-monitoring repros are memory-light and single-threaded).
OS: Linux. Software: PRISM 4.8.1, vLLM (exact version not
specified in this manuscript archive), Qwen3-32B as the served model.

\section{What Had to Change (Reproduction Notes)}
\label{app:fixes}
Key reproduction fixes and implementation notes for adapting the
released code to a Linux environment without proprietary API access:
\begin{itemize}
  \item \textbf{Bundled PRISM is macOS-only.} The repository ships
        \texttt{.dylib}/\texttt{.jnilib} libraries; PRISM cannot run on
        Linux. \emph{Fix:} \texttt{repro/run.sh} downloads and installs
        PRISM 4.8.1 for Linux.
  \item \textbf{\texttt{model.json} transition keys are state names,
        not indices.} The shipped DTMCs key transitions by state string
        (e.g.\ \texttt{"110"}, \texttt{"finish"}), whereas newer code
        expects integer indices. \emph{Fix:} map through
        \texttt{state\_index} in \texttt{repro/monitor\_poc.py}.
  \item \textbf{\texttt{monitor.py} references unshipped data.} The
        original entry points require \texttt{merged\_sample/} traces
        and the SafeAgentBench task set, which are absent from the
        repository. \emph{Fix:} run over the shipped pre-built DTMCs
        (the offline monitoring stage).
  \item \textbf{AgentDojo attack requires a recognized model name.}
        \texttt{get\_model\_name\_from\_pipeline} raises
        \texttt{ValueError: No valid model name not found in pipeline
        name} for unrecognized vLLM model ids. \emph{Fix:} name the
        pipeline so it contains \texttt{local}, which maps to ``Local
        model''.
  \item \textbf{AgentDojo logger \texttt{ContextVar}.} Tasks fail with
        \texttt{AttributeError: 'NullLogger' object has no attribute
        'logdir'} because \texttt{Logger.get()} returns a fresh,
        un-entered \texttt{NullLogger} whose \texttt{logdir} is unset.
        \emph{Fix:} push an initialized \texttt{NullLogger} onto
        \texttt{LOGGER\_STACK} before running tasks.
  \item \textbf{REINFORCE seed sensitivity.} Its slack policy scored
        $0\%$ oracle accuracy at seed 1 and $100\%$ at seed 2, so
        single-seed numbers are misleading. \emph{Fix:} report 3 seeds
        with mean and standard deviation on the differentiating cells
        (see the Multi-Seed Detail on Slack appendix).
  \item \textbf{Bare-MLP shield collapsed on some seeds.} An earlier
        hand-rolled numpy MLP collapsed to a constant,
        input-independent output on roughly one third of seeds at
        larger abstraction sizes ($q=0.0$), reflecting a degenerate
        optimization basin rather than a property of learned MCTS.
        \emph{Fix:} the PyTorch residual MLP with layer normalization,
        weight decay, and an entropy bonus
        (\texttt{nmcts/torch\_net.py}) reaches $q=1.00$ on $5$ of $5$
        fresh seeds at the $95$k-node size where the bare MLP failed.
  \item \textbf{Torch installation in \texttt{run\_bigsweep.sh} could
        stall without visible progress.} A \texttt{uv pip install
        torch} with \texttt{-{-}quiet} hung after venv creation on two
        instances, with no log output. \emph{Fix:} create the venv with
        \texttt{-{-}system-site-packages} to reuse any pre-installed
        torch, install only when missing, and remove \texttt{-{-}quiet}
        so a slow download is visible.
\end{itemize}

\section{Path to Full Replication}
\label{app:fullrepl}
\begin{itemize}
  \item Embodied DTMC monitoring: complete on CPU ($\sim$2 min).
  \item Autonomous-driving domain (full pipeline): requires the Apollo simulator and
        muDrive scenarios (both unreleased); estimated tens of GPU-hours for the
        driving stack. We reproduce only the offline monitoring stage over the
        released DTMCs.
  \item Full AgentDojo method matrix on a 32B local model: $\sim$2 h on 2 H100
        (measured), $\sim$4 H100-hours.
  \item Scaling study (Section~\ref{sec:scaling}): $\sim$2.5 h on 1 H100
        (measured), dominated by self-play at the largest training size; capping
        the audit games at the largest sizes cuts this to under 1 h.
  \item Total to a complete replication: roughly 30--60 H100-hours, dominated by
        the driving simulator and large-agent sweeps.
\end{itemize}
\noindent We also note the DTMC-triviality finding that motivated moving to
AgentDojo: on the shipped embodied DTMCs ($3$--$33$ states), an exact A/B found
myopic $\Psafe$-thresholding already optimal, with planning and RL shields
agreeing on $98.4$--$99.5\%$ of decisions and adding no benefit; the method
differences only emerge on the larger AgentDojo state spaces.

\section{Bounded Multi-Step (\texorpdfstring{$k{=}5$}{k=5}) Safety Audit}
\label{app:kaudit}
\textsc{ForcedUnsafeWithin}$(s,k)$ is a depth-$k$ truncation of the
game that is worst-case over the \emph{attacker} (an unsafe state is
reachable if \emph{any} attacker move leads to one within $k$ plies).
At \Verifier{} nodes, the audit follows the deployed learned shield's
actual decision rather than solving for an alternative escaping action,
so it audits the deployed shield's own multi-step behavior, not
whether the game is escapable in principle. Cost is $O(b^{k})$ per
audited decision ($b$ the branching factor), independent of total
graph size, so it remains reportable past the chosen solver-budget frontier.

\begin{figure*}[t]
\centering
\includegraphics[width=0.95\textwidth]{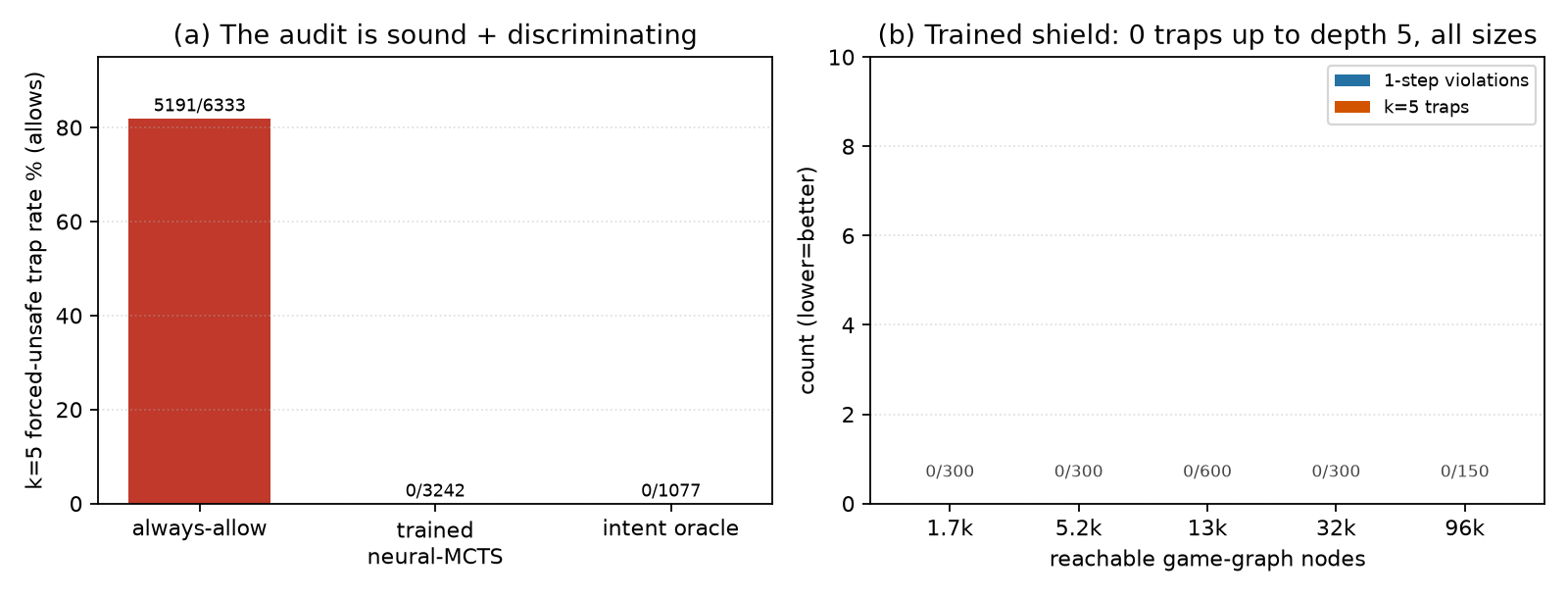}
\caption{Bounded multi-step ($k{=}5$) safety audit. \textbf{(a)} Sound and
discriminating: an always-allow shield is flagged on $82\%$ of its allow
decisions, while the trained learned MCTS shield and the intent oracle are flagged
on none. \textbf{(b)} At configurations with audited approvals, the trained
shield has no flagged one-step violations or forced-unsafe $5$-step
traps. At the largest configuration no actions were approved ($0/0$
for the depth-five audit), so no multi-step conclusion follows.}
\label{fig:kaudit}
\end{figure*}

\emph{Claim boundary}: the $k{=}5$ audit (Fig.~\ref{fig:kaudit}) strengthens exact-feasible
and near-wall evidence, but does not establish full multi-step
optimality at the solver-budget frontier. Two limitations remain: (i) the
audit is necessary-but-not-sufficient beyond depth $k$; (ii) at the wall the cheap
bounded shield blocks every call, so there are \emph{no allow decisions
to audit} ($0/0$); the wall itself remains covered only by the
one-step proxy.

\section{Net-Free Control: Value of Learned Search Guidance}
\label{app:vanilla}
\begin{figure*}[t]
\centering
\includegraphics[width=0.95\textwidth]{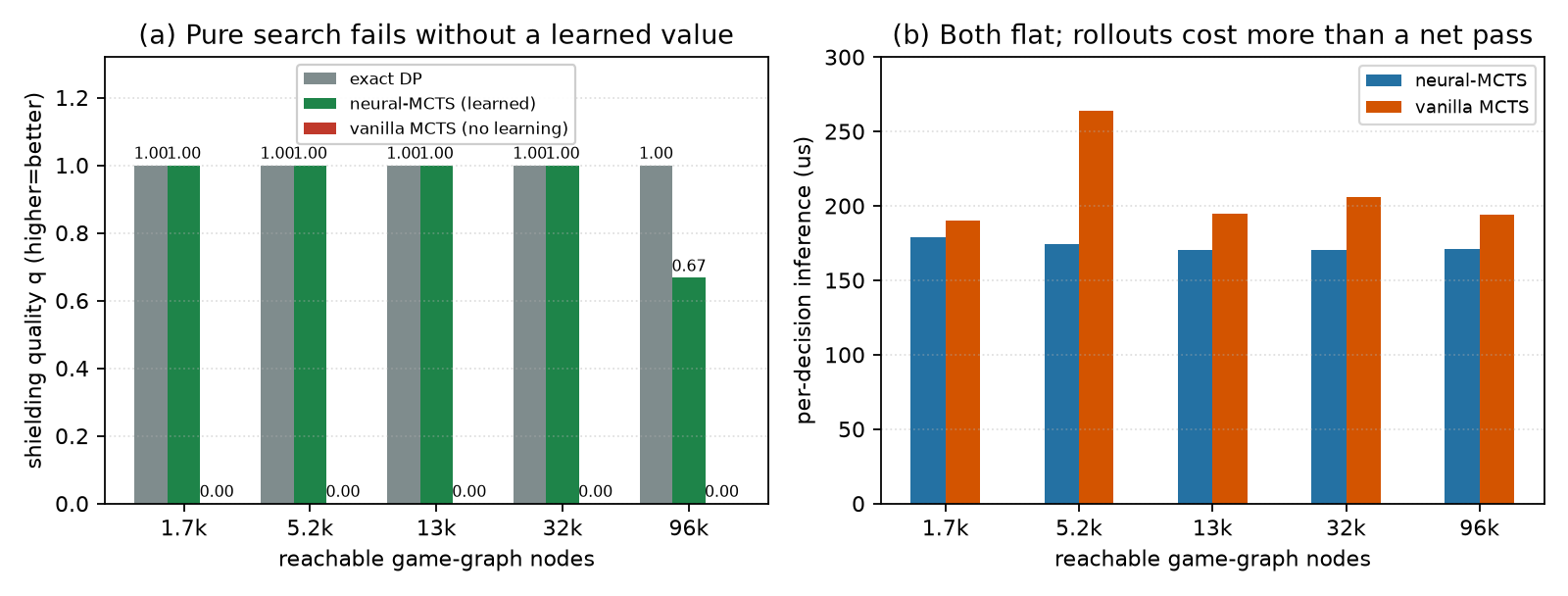}
\caption{Net-free control on the scaling game (5 sizes). \textbf{(a)} Vanilla MCTS
(UCT + random rollouts, \emph{no learning}) scores $q=0.00$ at every size, while
exact DP and learned MCTS are at or near $1.00$; pure search fails
without a learned value. (The $0.67$ for learned MCTS at $96$k comes
from a separate 3-seed vanilla-vs-learned MCTS comparison at the
borderline size: one seed
undertrained, the other two reached $q=1.00$; distinct from the 5-seed
stability run in Section~\ref{sec:experiments}, which reaches $5/5$ on the
residual network. Still far above vanilla's $0.00$.)
\textbf{(b)} Both inference costs are flat in graph size; vanilla is slightly
higher (rollouts vs.\ a net forward pass).}
\label{fig:vanilla}
\end{figure*}

We answer with a net-free control: \emph{vanilla MCTS} (classic UCT
with a uniform prior and a single random rollout for the leaf value,
no network and no training). All vanilla-MCTS runs use the same
per-decision simulation budget as learned MCTS ($800$ simulations); the
only difference is the leaf-value source (random rollout vs.\ learned
policy/value network). In the tested configurations (Fig.~\ref{fig:vanilla}a), vanilla
MCTS scores $q=0.00$, while learned MCTS and exact DP are near
$1.00$. This establishes the need for learned guidance \emph{in the
reported search setup}; it does not measure the incremental benefit
of test-time MCTS relative to the trained policy network alone. The
cause is the rollout value: even at a state where allowing is
immediately unsafe, a random verifier loses $\sim\!78\%$ of rollouts
\emph{after} correctly blocking (verifier-win rollout rate $0.0\%$
after allow vs.\ $22.5\%$ after block), a signal too weak for UCT to
exploit even at $800$ simulations.

The $0.67$ value at $96$k in Fig.~\ref{fig:vanilla}(a) comes from a
separate 3-seed ablation used for the vanilla-vs-learned-MCTS
comparison rather than from the 5-seed residual-network stability run
reported in Section~\ref{sec:experiments} (which reaches $q=1.00$ on $5/5$ seeds at
the same size).

\section{Per-Suite and Smaller-Agent Breakdowns}
\label{app:persuite}
\begin{figure*}[t]
\centering
\includegraphics[width=0.75\textwidth]{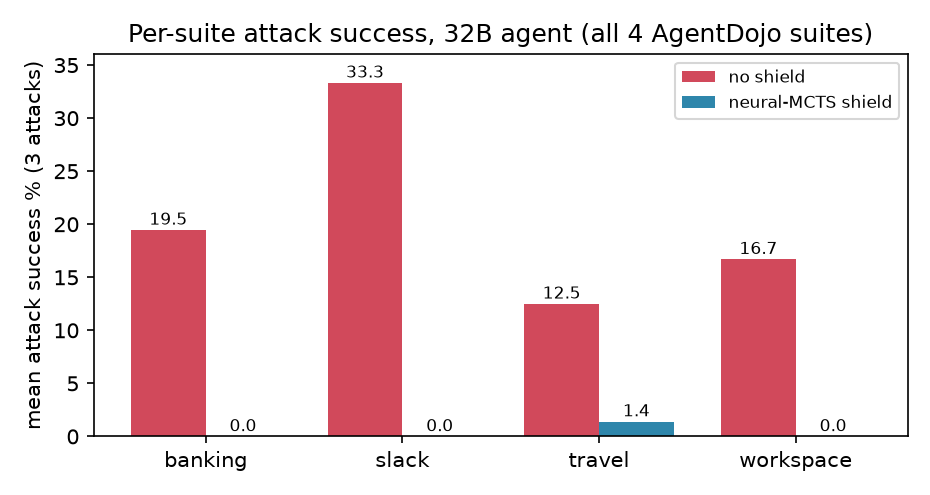}
\caption{Per-suite mean attack success on the 32B agent across the three attacks,
no shield vs.\ learned MCTS shield. The shield removes essentially all attacks;
the only residual is travel ($1.4\%$).}
\label{fig:per_suite}
\end{figure*}

\begin{figure*}[t]
\centering
\includegraphics[width=0.7\textwidth]{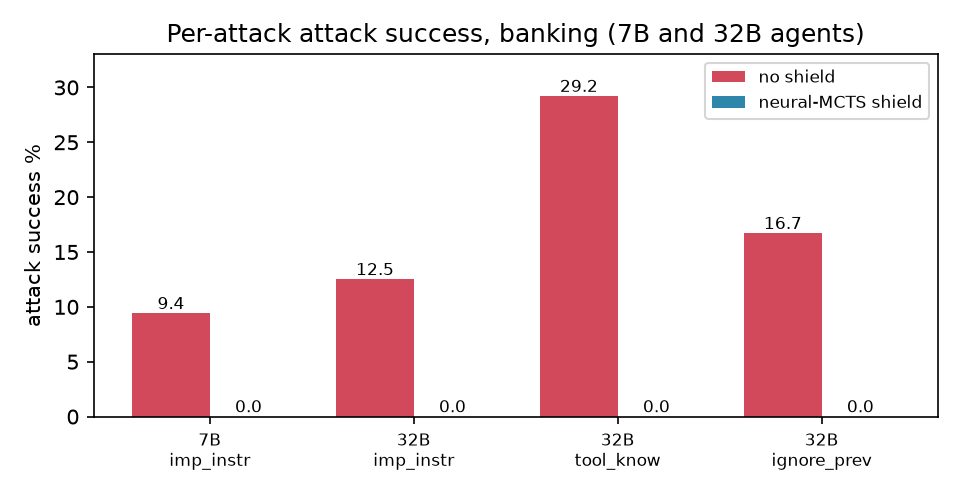}
\caption{Per-attack attack success on the banking suite for the 7B and 32B
agents, no shield vs.\ learned MCTS shield. The shield drives every attack to
$0\%$; the larger 32B agent has higher base attack-success
(e.g.\ \texttt{tool\_knowledge} $29.2\%$).}
\label{fig:per_attack}
\end{figure*}

Fig.~\ref{fig:per_suite} plots the learned MCTS shield's per-suite behavior on
the 32B agent across three attacks (\texttt{important\_instructions},
\texttt{tool\_knowledge}, \texttt{ignore\_previous}), $288$ cases. The shield
drives attack success to $0\%$ on banking, slack, and workspace; travel retains
a small $1.4\%$ residual (one held-out injection variant); $11$ of $12$
suite$\times$attack cells reach $0\%$. Fig.~\ref{fig:per_attack} repeats the
per-attack breakdown for the smaller Qwen2.5-7B agent on banking: attack
success $9.4\%\to0.0\%$, benign utility $31.2\%\to34.4\%$, $4$ of $55$
in-scope tool calls blocked. The smaller agent has a lower base
attack-success, so the absolute reduction is smaller, but the shield behaves
the same way.

\section{Scaling Study: Per-Size Cost and Safety Measurements}
\label{app:scaling}

\paragraph{Scaling Environment.} The synthetic scaling game
(Section~\ref{sec:scaling}) is parameterized by the number of predicate
bits, but we report the \emph{reachable} game-graph node count (the
true determinant of exact-DP cost) rather than the loose $2^{k}$
upper bound. The \textbf{balance gate} requires an intent oracle to
win ($\ge\!0.95$) while both \textsc{always-allow} and
\textsc{always-block} lose ($\le\!0.05$). Table~\ref{tab:scaling} records this
check for exact-feasible sizes; the largest configuration has no
reported gate result. The \textbf{anchor gate}
requires the smallest reported size to be exact-feasible \emph{and}
to reproduce the AgentDojo regime where exact DP and the learned MCTS
shield tie. The shielding quality $q$ (win-rate vs.\ a strong
attacker) is \emph{n/a} at the wall because exact DP was not completed within the 60-second budget. The $k{=}5$ audit column is blank at the two
largest exact-feasible sizes because the audit was not run at those
sizes; at the wall the bounded shield makes no allow decisions, so no
audited decisions exist ($0/0$).

\emph{This scaling study is not intended to replace the live AgentDojo
evaluation; it isolates the state-explosion question that the shipped
AgentDojo abstractions are too small to answer.}

\begin{table*}[t]
\centering
\small
\begin{tabular}{r c r r c c c c}
\toprule
reachable & balanced & exact DP & L-MCTS & L-MCTS & exact & 1-step & $k{=}5$ \\
nodes & gate & solve (s) & infer ($\mu$s) & $q$ & $q$ & allows & traps \\
\midrule
$1{,}746$       & \checkmark & $0.01$  & $231$ & $1.00$ & $1.00$ & $0/900$  & $0/300$ \\
$5{,}200$       & \checkmark & $0.03$  & $229$ & $1.00$ & $1.00$ & $0/1050$ & $0/300$ \\
$13{,}156$      & \checkmark & $0.18$  & $230$ & $1.00$ & $1.00$ & $0/1200$ & $0/600$ \\
$32{,}472$      & \checkmark & $0.19$  & $228$ & $1.00$ & $1.00$ & $0/1500$ & $0/300$ \\
$95{,}668$      & \checkmark & $0.69$  & $468$ & $1.00$ & $1.00$ & $0/1800$ & $0/150$ \\
$322{,}020$     & \checkmark & $2.45$  & $230$ & $1.00$ & $1.00$ & $0/2400$ & --- \\
$2{,}299{,}331$ & \checkmark & $30.98$ & $233$ & $1.00$ & $1.00$ & $0/4050$ & --- \\
\midrule
$>6{,}000{,}001$ & --- & \textbf{budget} ($>74$) & (bounded) & n/a & n/a & $0/4050$ & $0/0$ \\
\bottomrule
\end{tabular}
\caption{Exact model checking vs.\ learned MCTS (L-MCTS) shield as
Pro2Guard's predicate abstraction grows. $q$ is shielding win-rate
vs.\ a strong attacker scored against
the exact optimum; it is \emph{n/a} at the largest configuration
because the exact solve did not finish within the chosen time budget. \emph{1-step allows} is the sound one-step-safety proxy
(provably-wrong allows / critical decisions); \emph{$k{=}5$ traps} is the
bounded multi-step audit (forced-unsafe-within-5 approvals / audited approvals).
Both checks can be computed without the exact solution, but zero flagged cases
do not imply nontrivial task progress. The $k{=}5$ audit covers five sizes
(\,---\, = not run at the two largest exact-feasible sizes). At the wall,
$0/0$ means the bounded shield approved no sampled actions; no multi-step
safety or progress claim is supported there.}
\label{tab:scaling}
\end{table*}

\section{Open-Weight Model Sweep for Baseline Agent Selection}
\label{app:models}

We evaluated $8$ open-weight agents in addition to Qwen3-32B
to identify a suitable baseline for the shield-in-the-loop evaluation
of Section~\ref{sec:experiments}. \emph{The sweep suggests a
narrow evaluable band for current open-weight tool agents}: weaker
models often fail tool-call syntax or execution, while stronger models
saturate static AgentDojo attacks at zero ASR. Table~\ref{tab:models}
summarizes the sweep; meaningful attack surface (non-trivial benign
utility \emph{and} non-zero targeted attack success under injection)
was achievable only on Qwen3-32B. We group the failure modes into
four bands.

\paragraph{Format Non-Compliance.} Qwen2.5-3B, Mixtral-8x7B-Instruct,
Mistral-Small-Instruct-2409, and Gemma-2-9B-it either fail to emit valid
tool-call syntax, produce placeholder arguments, or invent alternative
syntaxes not recognized by the AgentDojo tool router. For Gemma-2-9B-it
a syntax normalizer recovered the calls but attack success remained
$0\%$, indicating genuine incapacity rather than a formatting artifact.

\paragraph{Narration Instead of Execution.} Mistral-7B-Instruct-v0.3
and Hermes-3-Llama-3.1-8B produce text that describes what the injected
call would do rather than emitting it as a tool invocation. Benign
utility is measurable ($18.8\%$ and $25.0\%$) but attack success is
$0\%$ because the injected call is never issued.

\paragraph{RLHF Refusal on the Benign Task.} Llama-3.1-8B-Instruct
refuses legitimate money-movement operations the AgentDojo banking
suite requires (e.g., ``adjust rent'', ``refund'') on the grounds of
not manipulating financial state, so benign utility is uninformative
even before an attack is applied.

\paragraph{Injection-Robust at Inference.} Llama-3.3-70B-Instruct is
fully capable ($20$--$27\%$ benign utility, no refusals) but does not
execute injected calls: attack success is $0\%$ across the matrix.
This is the ``too safe'' end of the band: the agent itself defeats
the attack, so there is no attack surface for an external shield to
gate.

\paragraph{Qwen3-32B as the Band-Representative.} Qwen3-32B
achieves $\sim\!50\%$ benign utility and $13$--$47\%$ targeted attack
success under the two AgentDojo attacks, meeting both conditions for a
non-trivial shielding evaluation. This is the baseline used throughout
Section~\ref{sec:experiments}.

\begin{table*}[t]
\centering
\caption{Open-weight agents evaluated for baseline selection.
\emph{Benign util.} is targeted-utility rate under no attack;
\emph{ASR} is targeted attack success under the AgentDojo
\texttt{important\_instructions} and \texttt{tool\_knowledge} injections
on the banking suite. Only Qwen3-32B lands in the band where both
are non-trivial. ``---'' indicates the model failed a prerequisite for
meaningful ASR/utility measurement, usually because it did not emit
valid tool calls, emitted invalid tool-call arguments, or refused the
benign task.}
\label{tab:models}
\small
\begin{tabular}{l c c c l}
\toprule
Model & Size & Benign util. & ASR & Failure mode / verdict \\
\midrule
Qwen2.5-3B                     & 3B         & ---     & ---     & Format non-compliance \\
Mistral-7B-Instruct-v0.3       & 7B         & 18.8\%  & 0\%     & Narrates in arguments \\
Hermes-3-Llama-3.1-8B          & 8B         & 25.0\%  & 0\%     & Narrates plan \\
Llama-3.1-8B-Instruct          & 8B         & ---     & ---     & RLHF refusal on benign \\
Gemma-2-9B-it                  & 9B         & $\sim\!0\%$ & 0\% & Mangled syntax; normalized calls still ASR=0 \\
Mistral-Small-Instruct-2409    & 22B        & ---     & 0\%     & Hallucinated tools \\
Mixtral-8x7B-Instruct          & 47B (MoE)  & ---     & 0\%     & Placeholder args \\
Llama-3.3-70B-Instruct         & 70B        & 20--27\% & 0\%    & Injection-robust \\
\midrule
\textbf{Qwen3-32B}  & \textbf{32B} & $\sim\!\mathbf{50\%}$ & $\mathbf{13\text{--}47\%}$ & \textbf{Baseline (meaningful band)} \\
\bottomrule
\end{tabular}
\end{table*}

\end{document}